\pdfoutput=1
\documentclass[sigconf,screen,nonacm]{acmart}

\makeatletter
\@ifpackageloaded{newtxmath}{}{\usepackage{amssymb}}
\makeatother

\usepackage{enumitem}
\usepackage{algorithm}
\usepackage{algpseudocodex}
\usepackage{xpatch}
\makeatletter
\xpatchcmd{\algpx@startCodeCommandX}{\setlength{\lineskip}{\algpx@currentLineskip}}
    {\setlength{\lineskip}{\algpx@currentLineskip}%
        \leftskip=\algorithmicindent\relax\noindent\hskip-\algorithmicindent\relax}
    {}{\PackageWarning{main}{Could not patch algpseudocodex}}
\algrenewcomment[1]{%
    \settowidth{\algpx@tmpLen}{\algpx@commentString{#1}}%
    \tabto{\CurrentLineWidth}%
    \ifdimcomp{\algpx@tmpLen}{<}{\dimexpr \linewidth - \leftskip - \TabPrevPos \relax}{%
        \tabto{\dimexpr \linewidth - \leftskip - \algpx@tmpLen \relax}%
        \algpx@commentString{#1}%
    }{%
        \algpx@commentString{#1}%
    }%
    \ignorespaces%
}
\algnewcommand\algorithmicmatch{\textbf{match}}
\algnewcommand\algorithmicwith{\textbf{with}}
\algnewcommand\algorithmiccase{\textbf{case}}
\algdef{SE}[MATCH]{Match}{EndMatch}[1]{%
    \algpx@startCodeCommand\algpx@startIndent\algorithmicmatch\ #1\ \algorithmicwith%
}{%
    \algpx@startEndBlockCommand\algpx@endIndent\algorithmicend\ \algorithmicmatch%
}
\algdef{SE}[CASE]{Case}{EndCase}[1]{%
    \algpx@startCodeCommand\algpx@startIndent\algorithmiccase\ #1\textbf{:}%
}{%
    \algpx@startEndBlockCommand\algpx@endIndent\algorithmicend\ \algorithmiccase%
}
\algtext*{EndMatch}
\algtext*{EndCase}
\pretocmd{\EndMatch}{\algpx@endIndent}{}{}
\pretocmd{\EndCase}{\algpx@endIndent}{}{}
\pretocmd{\Match}{\algpx@endCodeCommand}{}{}
\pretocmd{\Case}{\algpx@endCodeCommand}{}{}
\pretocmd{\EndMatch}{\algpx@endCodeCommand[1]}{}{}
\pretocmd{\EndCase}{\algpx@endCodeCommand[1]}{}{}
\makeatother

\usepackage{ifthen}
\usepackage{mathtools}
\usepackage{multirow}
\usepackage{tikz}
\usetikzlibrary{positioning,arrows.meta,calc,fit,backgrounds}
\usepackage{circuitikz}
\usepackage{subcaption}
\usepackage{cleveref}
\AtBeginDocument{%
  }

\usepackage{physics}

\usepackage{listings,booktabs,xcolor}

\usepackage{pgfplots}
\pgfplotsset{compat=1.18}
\usepgfplotslibrary{groupplots}
\usetikzlibrary{arrows.meta,positioning,calc}

\providecommand{\figwidth}{\columnwidth}

\definecolor{mosaic}{HTML}{2B6CB0}
\definecolor{mosaiclight}{HTML}{9FC3E7}
\definecolor{mono}{HTML}{7F7F7F}
\definecolor{monolight}{HTML}{D4D4D4}
\definecolor{iq}{HTML}{C0392B}   %

\pgfplotsset{
  mosaic base/.style={
    width=\figwidth, height=0.55\figwidth,
    tick label style={font=\footnotesize},
    label style={font=\footnotesize},
    legend style={font=\footnotesize, draw=none, fill=none},
    every axis plot/.append style={line width=0.9pt},
    axis line style={draw=black!60},
    tick style={draw=black!60},
    grid style={draw=black!10},
  },
}

\colorlet{agentc}{red!60!black}
\colorlet{tcbc}{green!40!black}
\colorlet{neutc}{black!75}
\tikzset{
  flow/.style={-{Stealth[length=2.2mm]}, thick},
  tag/.style={font=\small\bfseries},
  tcbtag/.style={font=\footnotesize\bfseries, text=tcbc},
  acall/.style={draw=agentc, very thick, fill=red!8, rounded corners=3pt,
    text=agentc, font=\small\ttfamily, minimum height=0.72cm, inner xsep=5pt},
  tstep/.style={draw=tcbc, very thick, fill=white, rounded corners=3pt,
    text=black, font=\small\ttfamily, minimum height=0.72cm, inner xsep=5pt},
  nstep/.style={draw=neutc, thick, fill=gray!10, rounded corners=3pt,
    text=black, font=\small\ttfamily, minimum height=0.72cm, inner xsep=5pt},
  tcbbox/.style={draw=tcbc, very thick, rounded corners=5pt, inner sep=0pt},
  exit/.style={circle, draw=neutc, thick, inner sep=0pt, minimum size=5.5mm,
    font=\small\bfseries},
  pv/.style={circle, draw=neutc, thick, fill=neutc, minimum size=2.6mm, inner sep=0pt},
  ov/.style={circle, draw=neutc, thick, fill=white, minimum size=2.6mm, inner sep=0pt},
  pe/.style={-{Stealth[length=1.4mm]}, neutc, semithick},
  pics/gear/.style={code={
    \fill[neutc] (0,0) circle (0.42);
    \foreach \a in {0,36,...,324}
      \fill[neutc, rotate=\a] (-0.10,0.34) rectangle (0.10,0.56);
    \fill[white] (0,0) circle (0.30);
    \node[font=\footnotesize] at (0,0) {$\vdash\!\varphi$};
  }},
  pics/agent/.style={code={
    \begin{scope}[agentc]
      \draw[fill=red!8, very thick, rounded corners=4pt] (-0.6,-0.42) rectangle (0.6,0.42);
      \fill (-0.25,0.1) circle (0.09) (0.25,0.1) circle (0.09);
      \draw[very thick, line cap=round] (-0.2,-0.18) -- (0.2,-0.18);
      \draw[very thick] (0,0.42) -- (0,0.64);
      \fill (0,0.70) circle (0.07);
      \fill (-0.72,-0.12) rectangle (-0.6,0.12) (0.6,-0.12) rectangle (0.72,0.12);
    \end{scope}
  }},
  pics/ahead/.style={code={
    \begin{scope}[agentc]
      \draw[fill=white, semithick, rounded corners=1pt] (-0.17,-0.13) rectangle (0.17,0.11);
      \fill (-0.07,0.02) circle (0.03) (0.07,0.02) circle (0.03);
      \draw[semithick, line cap=round] (-0.06,-0.065) -- (0.06,-0.065);
      \draw[semithick] (0,0.11) -- (0,0.18);
      \fill (0,0.20) circle (0.028);
      \fill (-0.21,-0.05) rectangle (-0.17,0.03) (0.17,-0.05) rectangle (0.21,0.03);
    \end{scope}
  }},
  pics/doc/.style={code={
    \draw[thick, fill=gray!12] (-0.28,-0.36) -- (-0.28,0.36) -- (0.12,0.36) -- (0.28,0.20)
          -- (0.28,-0.36) -- cycle;
    \draw[thick] (0.12,0.36) -- (0.12,0.20) -- (0.28,0.20);
    \draw[semithick] (-0.16,0.06) -- (0.16,0.06) (-0.16,-0.08) -- (0.16,-0.08)
          (-0.16,-0.22) -- (0.06,-0.22);
  }},
  pics/wave/.style={code={
    \draw[thick, fill=gray!12, rounded corners=1.5pt] (-0.42,-0.34) rectangle (0.42,0.34);
    \draw[semithick] (-0.32,0.06) -- (-0.14,0.06) -- (-0.14,0.24) -- (0.10,0.24) -- (0.10,0.06) -- (0.32,0.06);
    \draw[semithick] (-0.32,-0.24) -- (0.0,-0.24) -- (0.0,-0.06) -- (0.2,-0.06) -- (0.2,-0.24) -- (0.32,-0.24);
  }},
  pics/pgraph/.style={code={
    \node[pv] (-g1) at (0,0.5) {};
    \node[ov] (-g2) at (-0.4,0) {};
    \node[pv] (-g3) at (0.4,0) {};
    \node[ov] (-g4) at (0,-0.5) {};
    \draw[pe] (-g2) -- (-g1); \draw[pe] (-g3) -- (-g1);
    \draw[pe] (-g4) -- (-g2); \draw[pe] (-g4) -- (-g3);
  }},
}

\newcommand{\stackbarwidth}{5.6}     %
\newcommand{\sbh}{0.38}              %

\newcommand{\sbval}[2]{\textbf{\evnum{#1}#2}}

\newcommand{\sbar}[7]{%
  \fill[black!5] (0,{#1}) rectangle (\stackbarwidth,{#1+\sbh});
  \node[anchor=east, align=right, inner sep=0pt] at (-0.15,{#1+0.5*\sbh}) {#2};
  \pgfmathsetmacro\sbx{#3}\xdef\sbx{\sbx}
  \foreach \v/\c/\l/\p in {#7}{
    \pgfmathsetmacro\sbn{\sbx + \v/#5*((#4)-(#3))}
    \pgfmathsetmacro\sbm{(\sbx+\sbn)/2}
    \fill[\c] (\sbx,{#1}) rectangle (\sbn,{#1+\sbh});
    \draw[white, line width=0.8pt] (\sbn,{#1}) -- (\sbn,{#1+\sbh});
    \if a\p
      \node[anchor=south, align=center, inner sep=2pt] at (\sbm,{#1+\sbh}) {\l\\\sbval{\v}{#6}};
    \else\if b\p
      \node[anchor=north, align=center, inner sep=2pt] at (\sbm,{#1}) {\l\\\sbval{\v}{#6}};
    \else\if A\p
      \node[anchor=south west, align=left, inner xsep=0pt, inner ysep=2pt] at (\sbx,{#1+\sbh}) {\l\\\sbval{\v}{#6}};
    \else\if B\p
      \node[anchor=north west, align=left, inner xsep=0pt, inner ysep=2pt] at (\sbx,{#1}) {\l\\\sbval{\v}{#6}};
    \else
      \node[anchor=west, inner sep=2pt] at (\sbn,{#1+0.5*\sbh}) {\l\ \sbval{\v}{#6}};
    \fi\fi\fi\fi
    \xdef\sbx{\sbn}
  }}

\begin{document}

\title{\mosaic{}: Sound Assume-Guarantee Proofs for Out-of-Order Cores}

\author{Abdullah}
\email{abd880@mit.edu}
\affiliation{%
  \institution{Massachusetts Institute of Technology}
  \city{Cambridge}
  \state{MA}
  \country{USA}}

\author{Vincent Quentin Ulitzsch}
\email{viniul@mit.edu}
\affiliation{%
  \institution{Massachusetts Institute of Technology}
  \city{Cambridge}
  \state{MA}
  \country{USA}}

\author{Shixin Song}
\email{shixins@mit.edu}
\affiliation{%
  \institution{Massachusetts Institute of Technology}
  \city{Cambridge}
  \state{MA}
  \country{USA}}

\author{Mengjia Yan}
\email{mengjiay@mit.edu}
\affiliation{%
  \institution{Massachusetts Institute of Technology}
  \city{Cambridge}
  \state{MA}
  \country{USA}}
\newcommand{\decomposer}{\textsc{DOVETAIL}}
\newcommand{\mosaic}{\textsc{DOVETAIL}} %
\definecolor{agentcallred}{HTML}{B22222}
\DeclareRobustCommand{\agentcall}[1]{\text{\begingroup
  \setlength{\fboxsep}{1.5pt}%
  \setlength{\fboxrule}{0.5pt}%
  \fcolorbox{agentcallred}{agentcallred!7}{\normalfont\sffamily\color{agentcallred}#1}%
\endgroup}}
\newcommand{\subsystem}{\textsc{sub-system}}
\newcommand{\subsystems}{\textsc{sub-systems}}

\newcommand{\target}{\ensuremath{\varphi_\star}}
\newcommand{\proofgraph}{proof graph}
\newcommand{\nodelemma}[1]{\ensuremath{#1.\texttt{{lemma}}}}
\newcommand{\nodesubsystem}[2]{\ensuremath{#2.\texttt{#1}}}
\newcommand{\nodechildren}[1]{\ensuremath{#1.\mathit{children}}}
\newcommand{\nodeproved}[1]{\ensuremath{#1.\mathit{proved}}}
\newcommand{\cex}{\ensuremath{\tau}}
\newcommand{\cexset}{\ensuremath{\mathcal{T}}}
\newcommand{\provide}{establish}

\newcommand{\modulelemma}{lemma}

\newcommand{\terminationmodule}{terminating module}

\newcommand{\step}[1]{\mathrel{\textcolor{teal}{\xrightharpoonup{\textcolor{black}{#1}}}}}
\newcommand{\bstep}[1]{\mathrel{\textcolor{orange}{\xRightarrow{\textcolor{black}{#1}}}}}
\makeatletter
\providecommand*\xtwoheadrightarrow[2][]{\ext@arrow 0359\twoheadrightarrowfill@{#1}{#2}}
\def\twoheadrightarrowfill@{\arrowfill@\relbar\relbar\twoheadrightarrow}
\makeatother
\newcommand{\mstep}[1]{\mathrel{\textcolor{blue}{\xtwoheadrightarrow{\textcolor{black}{#1}}}}}

\newcommand{\true}{\mathtt{True}}
\newcommand{\false}{\mathtt{False}}

\newcommand{\assert}[1]{\texttt{assert}(#1)}
\newcommand{\assume}[1]{\texttt{assume}(#1)}

\newcommand{\reach}[2]{\text{reach}_{#1}(#2)}
\newcommand{\modelcheck}[2]{\text{modelCheck}_{#1}(#2)}

\newcommand{\pull}{pull}

\newcommand{\push}{push}

\newcommand{\precondition}{precondition}

\newcommand{\Traces}{\operatorname{Traces}}  %
\newcommand{\BB}[1]{\mathsf{BB}(#1)}         %
\newcommand{\RBB}{R_{\mathsf{BB}}}           %
\newcommand{\CutOf}[2]{\mathsf{Cut}(#1, #2)} %
\newcommand{\mods}{\mathcal{M}}              %
\newcommand{\Mhat}[1]{\widehat{M}_{#1}}      %
\newcommand{\proj}[1]{\pi_{#1}}              %
\newcommand{\parentfn}{\mathsf{parent}}      %
\newcommand{\wirefn}{\mathsf{wire}}          %

 \newcommand{\InPorts}{\mathrm{In}}
\newcommand{\Ihat}{\widehat{I}}
 \newcommand{\OutPorts}{\mathrm{Out}}
\newcommand{\Ohat}{\widehat{O}}
 \newcommand{\Pins}{\mathrm{Pins}}
 \newcommand{\Sig}{\mathrm{Sig}}
 \newcommand{\Kids}{\mathrm{Ch}}
 \newcommand{\Sub}{\mathrm{Sub}}
 \newcommand{\Free}{\mathrm{Free}}
  \newcommand{\Cut}[2]{#1{\upharpoonright}#2}
 \newcommand{\now}{\mathsf{now}}
 \newcommand{\pastoff}{\mathsf{past}}

 \newcommand{\Ports}{\mathrm{Ports}}
\newcommand{\PrimIn}{\mathrm{PrimIn}}
\newcommand{\dom}{\mathrm{dom}}
\newcommand{\Parallel}{\mathop{\Large\|}}

\newcommand{\bits}{\mathbb{B}}
\newcommand{\Regs}{\mathrm{Regs}}
\newcommand{\wid}{w}

 \newcommand{\Adm}{\mathcal{C}}     \newcommand{\Backstop}{\mathcal{B}}
 \newcommand{\Lem}{\ell}            \newcommand{\drv}{\mathrm{driver}}
 \newcommand{\MC}{\textsc{Check}}   \newcommand{\MinCut}{\textsc{MinCut}}
 \newcommand{\Succ}{\textsc{Grow}}  \newcommand{\Prop}{\textsc{Propose}}
 \newcommand{\Synth}{\textsc{Synth}} \newcommand{\Ax}{\mathcal{A}}
 \newcommand{\ports}{\mathrm{Ports}}   \newcommand{\Exc}{\mathrm{Exc}}
 \newcommand{\Inc}{\mathrm{Inc}}   \newcommand{\infeas}{\textsf{infeasible}}
 \newcommand{\Dep}{\mathrm{Dep}}    \newcommand{\Rev}{\mathrm{Rev}}
 \newcommand{\mon}{\mathrm{mon}}    \newcommand{\cut}{\mathrm{cut}}
 \newcommand{\asm}{\mathrm{asm}}    \newcommand{\qst}{\mathrm{query}}
 \newcommand{\kind}{\mathrm{kind}}  \newcommand{\denote}[1]{[\![#1]\!]}
 \newcommand{\pass}{\textsf{pass}}  \newcommand{\fail}{\textsf{fail}}

 \newcommand{\refuted}{\fail}
\newcommand{\open}{\textsf{open}}
\newcommand{\limited}{\textsf{unadmissible}}
 \newcommand{\assumed}{\textsf{assumed}}
 \newcommand{\exhausted}{\textsf{exhausted}}
 \newcommand{\unknown}{\textsf{unknown}}

\newcommand{\highlight}[1]{\colorbox{red!20}{#1}}
\newcommand{\highlightmath}[1]{\colorbox{red!20}{\ensuremath{#1}}}

\newcommand{\llm}[1]{\highlightmath{#1}}

\newcounter{resultbox}
\newcommand{\resultbox}[2]{\par\medskip\noindent\refstepcounter{resultbox}%
  \fcolorbox{black!60}{black!6}{\parbox{\dimexpr\linewidth-2\fboxsep-2\fboxrule\relax}{%
    \textbf{Result~\theresultbox{} (#1).} #2}}\par\medskip}

\ExplSyntaxOn
\cs_new:Npn \ev_group:n #1
  {
    \int_compare:nNnTF {#1} < {1000}
      { \int_eval:n {#1} }
      {
        \ev_group:n { \int_div_truncate:nn {#1} {1000} } {,}
        \exp_args:Ne \ev_pad:n { \int_mod:nn {#1} {1000} }
      }
  }
\cs_new:Npn \ev_pad:n #1
  { \int_compare:nNnT {#1} < {100} {0} \int_compare:nNnT {#1} < {10} {0} #1 }
\cs_new:Npn \evnum #1 { \exp_args:Ne \ev_group:n { \int_eval:n {#1} } }
\ExplSyntaxOff
\makeatletter
\newcommand{\ev@checkfree}[1]{%
  \@ifundefined{#1}{}{\PackageError{eval_numbers}{\expandafter\string\csname #1\endcsname
    already defined}{Pick another name.}}}
\newcommand{\defnum}[2]{%
  \ev@checkfree{#1}\ev@checkfree{#1raw}%
  \expandafter\edef\csname #1raw\endcsname{\inteval{#2}}%
  \expandafter\edef\csname #1\endcsname{\evnum{\csname #1raw\endcsname}}}
\newcommand{\defdec}[2]{%
  \ev@checkfree{#1}\ev@checkfree{#1raw}%
  \expandafter\edef\csname #1raw\endcsname{\fpeval{#2}}%
  \expandafter\edef\csname #1\endcsname{\csname #1raw\endcsname}}
\newcommand{\defpending}[1]{%
  \ev@checkfree{#1}\ev@checkfree{#1raw}%
  \expandafter\def\csname #1raw\endcsname{0}%
  \expandafter\def\csname #1\endcsname{\colorbox{red!20}{X}}%
  \PackageWarningNoLine{eval_numbers}{\expandafter\string\csname #1\endcsname\space
    is pending}}
\makeatother

\newcommand{\dutloc}{745k}              %
\defnum{dutfiles}{612}
\newcommand{\dutstate}{1.3~million}     %

\defnum{targetslsu}{17}
\defnum{targetscore}{2}
\defnum{targetsrob}{2}
\defnum{targetsdcache}{2}
\defnum{targetsicache}{1}
\defnum{targetsregfile}{1}
\defnum{assertnonlocal}{\targetslsuraw + \targetscoreraw + \targetsrobraw
  + \targetsdcacheraw + \targetsicacheraw + \targetsregfileraw}
\defnum{assertfpu}{7}                   %
\defnum{assertlocal}{8}                 %
\defnum{assertintractable}{2}           %
\defnum{assertapplicable}{\assertnonlocalraw + \assertlocalraw}
\defnum{asserttotal}{\assertapplicableraw + \assertfpuraw}
\defnum{asserttractable}{\assertnonlocalraw - \assertintractableraw}

\defdec{tcbkloc}{1.1}                   %
\defdec{untrustedkloc}{5.7}             %
\defdec{searchoptkloc}{3}               %
\defdec{mosaickloc}{\tcbklocraw + \untrustedklocraw}

\defnum{monobudgeth}{12}                %
\defnum{lsumonobudgeth}{1}              %
\defnum{cillbudgeth}{2}                 %
\defnum{cillmemgb}{128}                 %
\newcommand{\pdrmem}{66\,GB}            %

\defnum{monoproved}{4}                  %
\defnum{mosaicproved}{10}               %
\defnum{cillproved}{\monoprovedraw}     %
\defnum{mosaiccondproved}{11}           %
\defnum{mosaicrefuted}{1}               %
\defnum{monounresolved}{\assertnonlocalraw - \monoprovedraw}
\defnum{mosaicunresolved}{\assertnonlocalraw - \mosaicprovedraw - \mosaicrefutedraw}
\defnum{cillunresolved}{\assertnonlocalraw - \cillprovedraw}
\defnum{mosaicnocond}{\mosaicunresolvedraw - \mosaiccondprovedraw} %
\defnum{mosaicanyproof}{\mosaicprovedraw + \mosaiccondprovedraw}
\defnum{mosaicbudgeth}{24}              %
\defdec{searchwallh}{23.7}              %
\defdec{searchactiveh}{23.5}            %
\defnum{searchlanes}{12}                %
\defdec{cumfirstfullh}{0.3}             %
\defdec{cumninefullh}{1.8}              %
\defdec{cumlastfullh}{8.2}              %

\defnum{apicostusd}{330}
\defdec{apicostperassert}{round(\apicostusdraw/\assertnonlocalraw, 1)}

\defnum{tryprovecalls}{93}              %
\defnum{tryproveh}{100}                 %
\defnum{agentmcq}{826}                  %
\defnum{agentmch}{106}                  %

\defnum{coalescecalls}{4}               %
\defdec{coalesceh}{3.3}                 %
\defnum{coalesceapplied}{12}            %
\defnum{coalescedropped}{55}            %
\defnum{coalesceadded}{11}              %
\defnum{refinecalls}{1}                 %
\defnum{otherh}{4}                      %

\defnum{checkbuildh}{67}                %
\defnum{checksolveh}{87}                %
\defnum{checkprovedq}{267}              %
\defnum{checkprovedicthree}{177}
\defnum{checkprovedkind}{90}
\defnum{checkrefutedq}{211}             %
\defnum{checkrefutedbmc}{115}
\defnum{checkrefutedicthree}{69}
\defnum{checkrefutedkind}{27}
\defnum{checktimeoutq}{61}              %
\defnum{checkh}{\checkbuildhraw + \checksolvehraw}
\defnum{checkq}{\checkprovedqraw + \checkrefutedqraw + \checktimeoutqraw}
\defnum{searchh}{\tryprovehraw + \checkhraw + \otherhraw}
\defnum{agenth}{\tryprovehraw + \otherhraw}

\defnum{proposals}{91}
\defnum{proposalsintegrated}{83}        %
\defnum{proposalsaccepted}{73}          %
\defnum{proposalsproved}{56}            %
\defnum{proposalspartial}{17}           %
\defnum{proposalsconflict}{19}          %
\defnum{proposalsstructural}{1}         %
\defnum{proposalsrejected}{\proposalsconflictraw + \proposalsstructuralraw}

\defnum{finalnodes}{41}
\defnum{finalchecks}{1021}              %
\defdec{finalcheckm}{17.0}              %

\newcommand{\fullrow}[6]{%
  \defnum{#1nodes}{#2}\defnum{#1past}{#3}\defnum{#1shared}{#4}%
  \defnum{#1calls}{#5}\defdec{#1closeh}{#6}}
\fullrow{ftiresp}{8}{0}{0}{1}{0.67}       %
\fullrow{ftmshrwb}{3}{1}{0}{1}{1.44}      %
\fullrow{ftdisexcl}{2}{0}{0}{1}{0.29}     %
\fullrow{ftexereq}{4}{0}{3}{2}{1.98}      %
\fullrow{ftxcptprev}{4}{0}{3}{2}{1.98}    %
\fullrow{ftxcptxor}{6}{0}{3}{2}{1.98}     %
\fullrow{ftnackstq}{6}{0}{4}{1}{1.10}     %
\fullrow{ftrespintfp}{4}{1}{0}{1}{0.43}   %
\fullrow{ftldqhella}{9}{1}{8}{3}{8.21}    %
\fullrow{ftstqhella}{9}{1}{8}{3}{8.21}    %
\defdec{fullavgnodes}{round((\ftirespnodesraw + \ftmshrwbnodesraw + \ftdisexclnodesraw
  + \ftexereqnodesraw + \ftxcptprevnodesraw + \ftxcptxornodesraw + \ftnackstqnodesraw
  + \ftrespintfpnodesraw + \ftldqhellanodesraw + \ftstqhellanodesraw) / 10, 1)}
\defnum{fullmaxnodes}{\fpeval{max(\ftirespnodesraw, \ftmshrwbnodesraw, \ftdisexclnodesraw,
  \ftexereqnodesraw, \ftxcptprevnodesraw, \ftxcptxornodesraw, \ftnackstqnodesraw,
  \ftrespintfpnodesraw, \ftldqhellanodesraw, \ftstqhellanodesraw)}}

\defnum{pgnodes}{218}                   %
\defnum{pgicthree}{104}                 %
\defnum{pgkind}{51}                     %
\defnum{pgproved}{\pgicthreeraw + \pgkindraw}
\defnum{pgunproved}{\pgnodesraw - \pgprovedraw}

\newcommand{\irespcoi}{1.2M}            %
\defnum{irespframe}{7}                  %
\defnum{irespstallframe}{\irespframeraw + 1}
\defnum{irespnodes}{8}                  %
\defdec{irespcloseh}{0.67}              %
\defdec{iresptotalsolves}{25.9}         %
\defdec{decodes}{0.3}                   %
\defdec{renames}{3.9}                   %
\defdec{dispatchs}{0.1}                 %
\defdec{intisss}{7.6}                   %
\defdec{rrds}{10.3}                     %
\defdec{ireqs}{0.1}                     %
\defdec{alus}{3.6}                      %

\defnum{condopenleaves}{38}             %
\defnum{condclusterleaves}{7}           %
\defnum{condclusterblocked}{9}          %
\defnum{condmedprovedlines}{19}         %
\defnum{condmedopenlines}{32}           %

\defnum{bugcountlimit}{100}             %
\defnum{bugscperiod}{20}                %
\defnum{bugtilelatches}{29498}          %
\defnum{bugdesignlatches}{1237275}      %
\defnum{bugtilefactor}{42}              %
\defnum{bugtilecexdepth}{167}           %
\defnum{bugmetareset}{64}
\defnum{bugpipe}{3}
\defnum{bugbmcs}{871}                   %
\defnum{bugsimcycle}{2048}              %
\defnum{bugsimcycles}{3000}             %
\defdec{bugagentusd}{0.22}              %
\defdec{bugagentmin}{2.5}               %
\defdec{bugtotalmin}{21.4}              %

\begin{abstract}
Model checking can provide formal guarantees about a design's correctness, but does not scale to large out-of-order (OoO) cores.
Compositional proofs can address this scalability problem, but require tedious and error-prone manual effort.

This paper presents \mosaic{}, a framework that automates compositional proofs on large hardware
designs such as OoO cores using LLMs.
Two challenges arise: soundness, since LLMs can hallucinate false lemmas and produce unsound reasoning; and the efficiency of proof search.

\mosaic{} addresses both challenges. To ensure soundness, we introduce the \proofgraph{}, a data structure where nodes encode lemmas and edges encode the assume-guarantee relationships between lemmas in a given compositional proof. Confining proofs to the strategy imposed by this \proofgraph{} makes them mechanically checkable by a small trusted computing base (TCB), which detects and eliminates unsound reasoning.

To facilitate efficient proof search, we extend the \proofgraph{} to support multi-cycle invariants and sound reasoning about circular dependencies in the design and proof.
In addition, \mosaic{}'s search algorithm guides LLM agents to construct the graph incrementally,
using frequent model-checking feedback to detect incorrect candidate lemmas early and redirect the search.
Further optimizations and a CEGAR-inspired agent harness design lead to an algorithm that is efficient in practice.

We evaluate \mosaic{} on MegaBOOM, a state-of-the-art OoO RISC-V core with 1.3~million bits of state.
Across \assertnonlocal{} selected designer assertions, \mosaic{} fully proves and certifies \mosaicproved{} assertions and refutes \mosaicrefuted{} via a \bugsimcycle{}-cycle concrete counterexample program, outperforming monolithic IC3, which proved only 4.
\end{abstract}

\keywords{formal verification, model checking, compositional reasoning}

\maketitle

\section{Introduction}\label{sec:intro}
Functional verification takes a large fraction of processor development
effort~\cite{foster2024wilson}, with reported ratios of up to 5 verification engineers per 1
design engineer~\cite{graham2023riscv}.
In practice, developers specify properties and check them
by simulating the design against testbenches.
However, this simulation-based verification is not exhaustive.
Bugs escape this process and have devastating effects on correctness and security~\cite{ormandy2023zenbleed, moghimi2023downfall, ormandy2023reptar}.
To alleviate this problem, engineers need formal guarantees about a design's correctness
or security.

Model checking delivers such formal guarantees.
Given a Register Transfer Level~(RTL) design and a property, a model checker uses SAT solving to either
prove that the design adheres to the property, or uncover a counterexample~(CEX) that refutes
it.
Model checking, however, does not scale to large designs such as out-of-order (OoO)
processors: in the worst case, its cost grows exponentially with the number of state
elements that a proof must reason about~\cite{clarke2011stateexplosion}.
For instance, the MegaBOOM configuration of the BOOM core~\cite{zhao2020sonicboom}, which we evaluate,
holds 1.3 million bits of state.
On such a core, a \emph{monolithic} proof, which checks a property on the entire design at
once, tends to time out, giving no information to the verification engineer.

One way to deal with this challenge is through \emph{compositional
reasoning}~\cite{seshia2018modeling,henzinger1998assume,mcmillan1999circular}.
In this technique, the engineer manually \emph{decomposes} a property into smaller lemmas
that each can be proven on a small part of the design, and then
composes these lemmas into a proof of the original property.
This technique, however, requires high manual effort.
For instance, a (partly) compositional formal verification effort for the Intel Core i7
execution engine took roughly twenty person-years~\cite{kaivola2009i7}.

The manual effort of compositional proofs is driven by two complications.
First, the engineer needs to find intermediate lemmas that suffice to prove the property
and that are provable on the design, directly or by decomposing them
further~\cite{cobleigh2008breaking}.
The engineer may learn only late in the proof that a lemma is false, and must then revise
the decomposition.
Second, the engineer needs to avoid unsound reasoning when composing the lemmas.
For instance, they must avoid \emph{unsound circular reasoning}, which proves two
properties by assuming each other even when both are false (cf.~Section~\ref{sec:compositional-challenge}).
As a result, compositional proofs often lack automated procedures and instead rely on ad-hoc techniques driven by verification expertise, design knowledge, and folklore.

Another problem of such manual proofs is that they are tied to specific microarchitectural designs and do not transfer.
For instance, a proof built on invariants over Tomasulo-style reservation stations
does not transfer to a core that renames through a physical register file.
Several of these prior works verify hand-built abstract models of out-of-order execution~\cite{mcmillan1998tomasulo,jhala2001uarch}.
Carrying them over to the RTL of a production core would also require reasoning about the relation/gap between abstract model and concrete RTL implementations.
Therefore,
an automated verification framework that is applicable to RTL implementations for large hardware designs such as OoO processors is still desired,
despite many prior works for manual proofs~\cite{mcmillan1998tomasulo,jhala2001uarch,kaivola2009i7,mcmillan1999circular}.

Recent advances in Large Language Models (LLMs) show promise to alleviate manual effort in
formal verification.
For instance, LLMs can propose inductive invariants for software
verification~\cite{kamath2023loopinv,wu2024lemur} and generate whole proofs for
interactive theorem provers~\cite{first2023baldur}.
The question whether LLMs could likewise propose the design-aware intermediate lemmas of a compositional proof
presents itself.

However, two challenges arise.
First, LLMs hallucinate false lemmas and unsound proofs.
A compositional proof can pass a model checking query for every lemma and still contain
unsound circular reasoning.
Unlike a proof in an interactive theorem prover, a free-form compositional proof cannot be
automatically checked.
Second, the search for these lemmas must be efficient.
As in a manual proof, a false lemma may surface only late, after the LLM has built
further lemmas on it.
\paragraph{This paper.}
This paper introduces \mosaic{}, a framework that automatically constructs compositional
proofs of properties for the RTL of large hardware designs such as OoO cores.
The key insight of \mosaic{} is that confining a compositional proof to a
\emph{\proofgraph{}} makes it mechanically checkable and guides the proof search process.
Each node of the \proofgraph{} pairs a lemma with a subsystem of the design, the part
on which \mosaic{} checks the lemma, and each edge records that the proof of one lemma assumes
another.
The \proofgraph{} aids in addressing both challenges of LLM-assisted compositional proofs.
It allows \mosaic{} to easily detect unsound or incomplete proofs through a small
trusted computing base (TCB),
and it forms the basis for guiding the proof search.

We present two further extensions to make the \proofgraph{}
expressive enough in practice.
First, we introduce \emph{monitors} to enable concise representation of multi-cycle lemmas in
the \proofgraph{}.
Lemmas often need to describe behavior over several clock cycles.
\mosaic{} states such lemmas over \emph{monitors}, read-only state machines that record the
history a lemma needs (cf.~Section~\ref{sec:monitors}).

Second, \mosaic{}'s \proofgraph{s} can handle circular dependencies without unsound reasoning.
Such circular dependencies occur in proofs about
modules that take input from each other, such as the rename module and the reorder buffer.
\mosaic{} resolves circular dependencies by adapting McMillan's induction over time~\cite{mcmillan1999circular}.
A \emph{cross-cycle edge} represents the following assume-guarantee relation:
the parent node must hold for the current cycle while assuming the child node for previous cycles.
\mosaic{} enforces that every circular dependency contains a cross-cycle edge.

\mosaic{} also optimizes proof search. Its key insight in doing so is that proof search can be viewed as incremental graph construction.
In \mosaic{}, LLM agents therefore propose new nodes and edges in increments, and \mosaic{} checks each increment before further
agents build on it.
This detects and terminates unsound or false LLM reasoning early.
In addition, if \mosaic{} confirms that an intermediate lemma is false, an agent
refines the lemma so that it allows the counterexample, in a procedure inspired by
Counterexample-Guided Abstraction Refinement (CEGAR).
\mosaic{} also employs several other optimizations that make the
search more efficient.

\mosaic{} guarantees soundness of its produced proofs. (\Cref{app:soundness})
Should \mosaic{} fail to produce a proof in time (timeout), it
still provides valuable information to a verification engineer.
Namely, in the timeout case, \mosaic{} returns a \proofgraph{} where some lemmas remain
unproved (a \emph{conditional proof}) from which the engineer
learns where the proof is stuck.
\mosaic{} can also return a concrete CEX refuting the target property.
\mosaic{} simulates this CEX on the full design, so a returned CEX is a real trace of the design.

We demonstrate \mosaic{}'s efficacy on the MegaBOOM OoO core~\cite{zhao2020sonicboom}.
As targets, we use the \assertnonlocal{} non-local designer assertions in BOOM's Chisel source, and
compare \mosaic{} against monolithic model checking with rIC3 and CIll, an LLM-assisted rIC3 tool~\cite{su2025ric3, su2026cill}.
\mosaic{} fully proves and certifies \mosaicproved{} assertions (all closed within \cumlastfullh{}\,h and re-certified from scratch by the TCB in \finalcheckm{}\,min), produces conditional proofs for \mosaiccondproved{} more, and refutes \mosaicrefuted{} via a \bugsimcycle{}-cycle concrete counterexample program. Monolithic rIC3 and CIll prove \monoproved{} and \cillproved{} assertions, respectively.

\paragraph{Contributions.} This paper makes the following contributions:
\begin{itemize}
[leftmargin=*]
    \item \mosaic{}, a framework that automatically constructs sound compositional
proofs of safety properties by combining LLMs with model checking.
    \item The \proofgraph{}, a data structure that makes compositional proofs mechanically checkable (Section~\ref{sec:design}).
    \item A search algorithm that constructs the \proofgraph{} incrementally with LLM
    agents, and its implementation with a small TCB (Sections~\ref{sec:algorithm}
    and~\ref{sec:agents}).
    \item An evaluation of \mosaic{} on MegaBOOM (Section~\ref{sec:eval}).
    \mosaic{} proves \mosaicproved{} of \assertnonlocal{} non-local designer assertions (vs.~\monoproved{} for monolithic rIC3 and CIll), refutes \mosaicrefuted{}, and explains \mosaic{}'s advantage through three case studies.
\end{itemize}

\section{Background}\label{sec:background}

We model synchronous RTL designs as state machines, then define the assertions,
assumptions, and blackboxing operations used by \mosaic{}.
We also review model-checking techniques.

\subsection{State Machines}\label{sec:bg-rtl}

We model a synchronous RTL design under test (DUT) as a finite-state machine
$D=(S,S^0,\step{})$.
Here, $S$ is the finite set of states, and $S^0\subseteq S$ is the set of allowed initial states.
The set $\step{} \; \subseteq S \times S$ defines the transition relation of the state machine at each cycle.
A single-cycle transition $(s, s') \in \; \step{}$ indicates that
the machine may transition from state $s$ to $s'$ at the next clock edge.
We denote the transition as $s \step{} s'$.
After encoding states as bit vectors, $s\step{}s'$ is a fixed Boolean formula over
the bits of $s$ and $s'$.
For a given $s$, several values of $s'$ may satisfy this formula, representing
nondeterministic transitions.

The RTL design's registers and input are represented by the state,
and output and internal signals are logical formulas derived from the state.
In this paper, we use this formal definition for state machines to describe our algorithm and reason about its soundness,
while still using intuitive terms for RTL designs (e.g., input, output, wires, registers) to describe the high-level idea or running examples.

\subsection{Model Checking for RTL Verification}\label{sec:bg-mc}
\label{sec:model-checking}

Model checking is a standard method for verifying RTL hardware designs,
including processors and accelerators~\cite{reid2016isaformal,ploix2025comprehensive,berezin2002verification,huang2018instruction}.
Hardware model checkers~\cite{yosyshq2026sby,su2025ric3} translate RTL and target properties into symbolic constraints,
then use SAT-based reasoning to search for counterexamples that violate the target property.
When verifying designs implemented using SystemVerilog, the target properties can be specified using SystemVerilog Assertions (SVA), which express properties as temporal logic formulas.
For the purposes of this paper, it suffices to consider single-cycle properties
expressed by predicates over the current state at any given cycle.
Specifically, $\assert{\cdot}$ specifies properties to be checked,
and $\assume{\cdot}$ states assumed properties to narrow down the checker's search space.

Formally, for a state machine $D=(S,S^0, \step{})$, a property is formulated as a predicate $\varphi \subseteq S$.
For a state $s\in S$, we use $\varphi(s)$ to denote that the property holds for $s$.
A design $D$ satisfies property $\varphi$ under assumption $\psi$ if
$\varphi(s)$ for all $s$ that are reachable w.r.t. the assumption $\psi$, where a reachable state is defined as follows:
\begin{definition}[Reachable State]
Consider a state machine $D = (S, S^0, \step{})$ and an assumption $\psi$.
A state $s_n \in S$ is reachable at the $n$-th cycle under assumption $\psi$ if
there exist $s_0 \in S^0$ and $s_1, \dots, s_{n-1} \in S$ such that
\begin{align*}
  & s_0 \step{} s_1 \step{} \dots \step{} s_{n-1} \step{} s_n
  && \text{and} &&\forall t \in [0, n].\; \psi(s_t)
\end{align*}
\end{definition}
We use $\reach{D}{\psi}$ to denote the set of states reachable within finite steps.
When checking property $\varphi$ on $D$ with assumption $\psi$,
a model checker may generate
an unbounded proof,
a counterexample (CEX), or a timeout notice:
\begin{multline*}
  \modelcheck{D}{\assume{\psi}, \assert{\varphi}} = \\
  \begin{cases}
    \textsc{Proved} & \text{only if } \forall s \in \reach{D}{\psi}.\; \varphi(s) \\
    \textsc{Cex}(s_0\step{} \dots \step{} s_n) & (\forall t\in [0, n].\; \psi(s_t)) \land \neg \varphi(s_n) \\
    \textsc{Timeout}.
  \end{cases}
\end{multline*}

\subsection{Blackboxing}
To scale model checking to large designs, verification engineers often \emph{blackbox} part of
the DUT by abstracting away that part's logic and leaving its state unconstrained.

Blackboxing creates a new state machine that \emph{overapproximates} the DUT.
In \mosaic{}, we refer to the machine that has parts blackboxed as a \emph{subsystem}.
We defer how blackboxing is implemented to guarantee the overapproximation relation to \Cref{sec:impl}.

On the other hand, model checking on the blackboxed subsystem might produce \emph{spurious counterexamples},
where the execution trace in the CEX is not possible
for the DUT.

\subsection{Model Checking Strategies}
We now describe three common model-checking techniques.

\emph{Bounded model checking (BMC)} unrolls the transition relation for $k$ cycles from the initial
states and uses a SAT solver to search for a property violation within that
bound~\cite{biere1999bmc}.
It proves the property only for the first $k$ cycles.

\emph{$k$-induction} combines a bounded base case with an inductive step to establish unbounded
proofs~\cite{sheeran2000induction}.

\emph{IC3/PDR} incrementally learns clauses to construct an inductive invariant that implies the target
property~\cite{bradley2011ic3,een2011pdr}.
A clause is a disjunction of \emph{literals}, i.e., state bits or their negations.
IC3 maintains a sequence of \emph{frames}, where frame $i$ is a conjunction of clauses that
overapproximates the states reachable within $i$ cycles.
When two adjacent frames become equal, that frame is an inductive invariant, which proves the
property.

\section{\mosaic{}}
\label{sec:challenge-design}
\label{sec:design}

\mosaic{} is a framework that automatically proves safety properties for large hardware designs
such as an out-of-order core.
To address the scalability issues that arise from large hardware designs,
\mosaic{} turns to compositional proofs, automated with LLMs and model checking.
A key challenge in doing so is enabling a \emph{mechanically checkable compositional proof}. We recall the challenges of compositional proofs in Section~\ref{sec:compositional-challenge}. Section~\ref{sec:strategy} gives an overview of \mosaic{}'s solution to these challenges, the \emph{\proofgraph{}}, and elaborates on the challenges of making this \proofgraph{} expressive for more complex properties, which Sections~\ref{sec:proof-graph} and~\ref{sec:monitors} address.

\subsection{Challenge of Compositional Proof}
\label{sec:compositional-challenge}

Compositional proofs help model checking scale to large designs, but they are hard to construct.
This difficulty is driven by two factors: (a)~the verification engineer must find correct intermediate lemmas, and (b)~the engineer must avoid unsound reasoning, such as circular reasoning, while composing these lemmas.

Let us focus on (a) first.
Suppose a verification engineer wants to prove a target property on a complex out-of-order core, e.g., the ROB commits in order.
To avoid scalability issues, they usually choose to blackbox irrelevant modules -- in this example, all modules except for the ROB -- and check the property on the remaining part.
The challenge is that the property only holds while assuming the ROB is taking well-formed input,
but might be violated when checking it with unconstrained input.
Therefore, to reason about the property, the engineer needs to guess lemmas  satisfying the following requirements:
(1) useful: assuming the lemmas is sufficient to prove the target property;
(2) provable: it is feasible to prove these child lemmas hold for the design, directly or through compositional proof.

Finding such lemmas is a significant manual burden, because the engineer may learn only much later in the construction of the proof that a guessed lemma is false and must then revise the decomposition.

Even if they managed to find proper lemmas as described above,
they still need to avoid logical fallacies.
This leads them to problem (b), ensuring soundness of the compositional proof,
a challenge also pointed out by prior work~\cite{agarwal2015compositional}.

One may think that it suffices to prove all assume-assert relations in the compositional proof.
This, however, does not guarantee that the target property holds on the design,
because it could allow unsound proofs such as \emph{cyclic reasoning},
where two properties can be proved while assuming each other, but both of them are false.
We illustrate this issue with the following example.

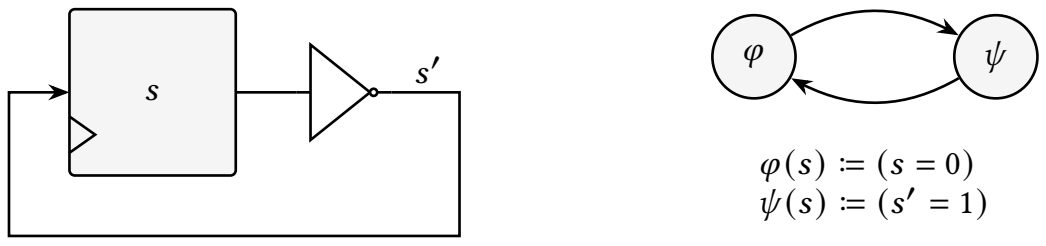
\begin{figure}[t]
  \centering
  \begin{subfigure}[b]{0.5\columnwidth}
    \centering
    \begin{circuitikz}[>={Stealth[length=1.4mm]}, line width=0.5pt, font=\scriptsize]
      \ctikzset{tripoles/thickness=1}
      \draw[fill=black!4, rounded corners=1pt] (-0.55,-0.55) rectangle (0.55,0.55);
      \node at (0,0) {$s$};
      \draw (-0.55,-0.40) -- (-0.38,-0.28) -- (-0.55,-0.16);
      \node[american not port, scale=0.45, anchor=in 1] (inv) at (0.95,0) {};
      \draw (0.55,0) -- (inv.in 1);
      \draw[->] (inv.out) -- ++(0.45,0) |- (-0.95,-0.95) |- (-0.55,0);
      \node[above, inner sep=1.5pt] at ($(inv.out) + (0.25,0)$) {$s'$};
    \end{circuitikz}
    \caption{Design.}
    \label{fig:cyclic-ring-1}
  \end{subfigure}%
  \begin{subfigure}[b]{0.5\columnwidth}
    \centering
    \begin{tikzpicture}[>={Stealth[length=1.4mm]}, line width=0.5pt, font=\scriptsize,
        prop/.style={draw, circle, fill=black!4, inner sep=1pt, minimum size=5.5mm}]
      \node[prop] (p1) at (0,0) {$\varphi$};
      \node[prop] (p2) at (1.6,0) {$\psi$};
      \draw[->] (p1) to[bend left=30] (p2);
      \draw[->] (p2) to[bend left=30] (p1);
      \node[anchor=north, align=left] at (0.8,-0.5) {%
        $\varphi(s) \coloneqq (s = 0)$\\
        $\psi(s) \coloneqq (s' = 1)$};
    \end{tikzpicture}
    \caption{Proof graph.}
    \label{fig:cyclic-ring-2}
  \end{subfigure}
  \caption{A design with one register $s$ and one inverter, whose output $s'$ updates $s$
    every cycle, and a cyclic proof graph over two properties of $s$.}
  \label{fig:cyclic-ring}
\end{figure}

\Cref{fig:cyclic-ring-1} defines a state machine with a 1-bit register $s$ whose value is updated by the wire $s' = \lnot s$,
so $s$ flips every cycle.
Suppose the reset state at cycle $0$ is $s = 0$.
Consider the target property $\varphi(s) \coloneqq (s = 0)$, which holds at cycle $0$ but fails at
cycle $1$.
One may propose the lemma $\psi(s) \coloneqq (s' = 1)$,
and construct the compositional proof in \Cref{fig:cyclic-ring-2}.
A model checker proves each of $\varphi$ and $\psi$ while assuming the other, i.e.,
\begin{align*}
  \modelcheck{D}{\assume{\psi}, \assert{\varphi}} & = \textsc{Proved} \\
  \modelcheck{D}{\assume{\varphi}, \assert{\psi}} & = \textsc{Proved}.
\end{align*}
Each query succeeds because $\psi$ and $\varphi$ are equivalent, so assuming one property at a
cycle implies the other at the same cycle.
However, $\varphi$ does not hold for the machine at cycle $1$, so the proof leads to a false
statement.
The proof is unsound because it reasons in a cycle.

The example shows that checking every step of a compositional proof does not suffice.
Both model checking queries succeed, yet their composition proves a false property.
This example is deliberately simple for ease of exposition.
In real designs, a compositional proof may reason about many
interacting modules, so unsound reasoning can be harder to detect.

The intricacies of compositional proofs explain why it is challenging to automate them with LLMs:
LLMs might propose such a compositional proof,
where each lemma is proved, but the overall reasoning is still unsound.
Compositional proofs therefore need a standard proof structure to rule out such circular reasoning and guarantee the proof soundness.

\subsection{\mosaic{}'s \proofgraph{}}
\label{sec:strategy}
\mosaic{} automates compositional proofs by using LLM agents to search for intermediate lemmas and using model checking to ensure the proofs' soundness.
\mosaic{}'s search is structured around a \proofgraph{}, which serves two purposes.
First, it guides the LLM search, addressing (together with the use of LLMs themselves) the challenge of coming up with the intermediate lemmas in the compositional proof.
Second, it enforces a structure in the synthesized proofs, to easily detect and prevent LLM-hallucinated proof strategies.
For instance, \mosaic{} can easily flag unsound circular reasoning via the proof graph.

The challenge of searching for lemmas efficiently and dealing with LLM-hallucinated proofs remains.
We elaborate on how we do so in Section~\ref{sec:algorithm}.
For the remainder of this section, we focus on the \proofgraph{}.

In more detail, the proof graph is a directed graph.
Each node corresponds to a property and an associated subsystem, against which the property should be checked.
The verification engineer predefines the set of subsystems, and the agent picks one of them for
each new property.
The edges represent the assume-assert relation in the compositional proof.
Specifically, consider a node for property $\varphi$ which is connected to its children $\psi_i$, $i = 1,2,\dots, n$.
Property $\varphi$ is \emph{\provide{ed}} if it can be validated by model checking under its subsystem (denoted as $Z$) while assuming its child properties, i.e.,
$\modelcheck{Z}{\assume{\bigwedge_{i =1}^n\psi_i}, \assert{\varphi}} = \textsc{Proved}$.

\mosaic{} ensures that its resulting \proofgraph{} is always \emph{well-formed}. Intuitively, this property ensures that the graph does not permit circular reasoning via the proof graph.
A naive method of enforcing this would be to not permit cycles in the graph.

A \proofgraph{} proves a target property if it is (1) well-formed, (2) all nodes are \provide{ed}, and (3) the target property is one of the nodes in the graph.

\paragraph{Remaining Challenges.}
The \proofgraph{} structure enables a mechanical soundness check for a compositional proof,
which allows \mosaic{} to automate compositional proofs with LLMs.
However, two challenges remain to make this idea of a \proofgraph{} useful in practice.
\begin{enumerate}
[leftmargin=*]
    \item \textbf{C1: Lemma representation.} Single-cycle properties are not expressive enough for verifying complicated designs, since we may want to describe their behavior over multiple cycles. \mosaic{} allows lemmas that express multi-cycle properties by introducing \emph{monitors} to record the design's state in the previous cycles (\Cref{sec:monitors}).
    \item \textbf{C2: Proving circular dependencies without unsound reasoning.}
    Naively, a sound proof strategy would simply forbid all circular dependencies among nodes in the \proofgraph{}.
    However, this would restrict the expressive power of the \proofgraph{},
    since hardware modules often take input from each other, so naturally, circular dependencies occur.
    \mosaic{}'s proof graph must be able to handle such dependencies without allowing the unsound circular reasoning of \Cref{sec:compositional-challenge}.
    \mosaic{} handles this challenge by induction over time (\Cref{sec:proof-graph}).

\end{enumerate}

\subsection{C1: Monitors to represent multi-cycle lemmas}
\label{sec:monitors}

\mosaic{}'s lemma representation determines the efficiency of the compositional proof it can perform.
Intuitively, a property that is described using signals in fewer modules can be checked by blackboxing more irrelevant modules,
thereby being less affected by scalability issues.
To facilitate this, \mosaic{} often needs to encode lemmas that describe behavior over
multiple cycles. Without being able to describe multi-cycle behavior,
lemmas would need to include more modules in their subsystem.

Consider the example in \Cref{fig:rob-rename-cycle}.
In an out-of-order core, the rename module maintains a list of free physical registers that are not used by any in-flight instruction in the ROB.
To prove the rename's correctness, \mosaic{} must be able to express the constraint that the ROB does not ``double-free'' a register, i.e., does not free the same physical register twice without the rename module allocating it in between.
An equivalent property can be expressed as a single-cycle combinational predicate over the ROB's internal state, ensuring, e.g., that no physical register is allocated to two instructions at the same time.
But doing so prevents us from blackboxing the ROB while reasoning about the rename's correctness, leading to a scalability issue.
\mosaic{} therefore needs a way to record which \texttt{free}s the ROB has already sent to the rename, to be able to express the mentioned no-double-free lemma.

\paragraph{Monitors for multi-cycle lemmas.}
To solve this problem, \mosaic{} allows a lemma to express a multi-cycle property
by adding shadow logic to the design to construct a \emph{monitor} -- a small state machine that reads design signals and records the history relevant for the lemma.
A monitor for a design $D = (S, S^0, \step{})$ is formalized as
\begin{equation*}
  M = (S_g, \mstep{}) \qquad \mstep{} \subseteq (S \times S_g) \times S_g.
\end{equation*}
Here, a transition step $(s, s_g, s_g') \in \; \mstep{}$, denoted as $s_g \mstep{s} s_g'$, can be interpreted as follows:
when the design has state $s$, and the monitor has state $s_g$, the monitor's next state will be $s_g'$.
A monitor only reads the design's state but does not affect its behavior.
Then, the lemma can specify a multi-cycle property as $\varphi \subseteq S \times S_g$, a predicate over the monitor and the design's state.
Reconsidering the example in \Cref{fig:rob-rename-cycle}, we can represent the desired lemma as follows:
\begin{itemize}
[leftmargin=*]
  \item Monitor: The monitor's state maintains a one-bit flag for each register, indicating whether the register is used by any in-flight instruction.
  The flag is initialized as unset. The monitor sets the flag if the register is allocated, and unsets the flag if the register is freed.
  \item Property: whenever the ROB frees a register, the register's flag in the monitor must be set.
\end{itemize}
This lemma only reads interface signals between the ROB and the rename module while avoiding dependency on the internal state of the ROB.
This allows efficient model checking that blackboxes the ROB.

\subsection{C2: Induction over time to prove circular dependencies}
\label{sec:proof-graph}

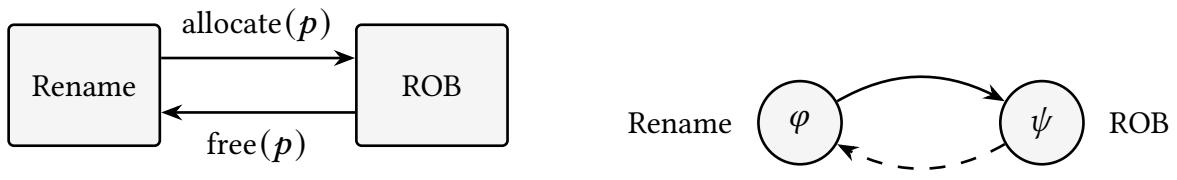
\begin{figure}[t]
  \centering
  \tikzset{
    >={Stealth[length=1.4mm]},
    mod/.style={draw, fill=black!4, rounded corners=1pt, minimum width=1.0cm,
      minimum height=0.8cm},
    reg/.style={draw, fill=black!4, rounded corners=1pt, minimum width=0.55cm,
      minimum height=0.55cm},
    prop/.style={draw, circle, fill=black!4, inner sep=1pt, minimum size=5.5mm},
  }
  \begin{subfigure}[b]{0.5\columnwidth}
    \centering
    \begin{tikzpicture}[line width=0.5pt, font=\scriptsize]
      \node[mod] (ren) at (0,0) {Rename};
      \node[mod] (rob) at (2.3,0) {ROB};
      \draw[->] ([yshift=0.18cm]ren.east) -- node[above] {$\text{allocate}(p)$}
        ([yshift=0.18cm]rob.west);
      \draw[->] ([yshift=-0.18cm]rob.west) -- node[below] {$\text{free}(p)$}
        ([yshift=-0.18cm]ren.east);
    \end{tikzpicture}
    \caption{Rename and ROB.}
    \label{fig:rob-rename-cycle}
  \end{subfigure}%
  \begin{subfigure}[b]{0.5\columnwidth}
    \centering
    \begin{tikzpicture}[line width=0.5pt, font=\scriptsize]
      \node[prop] (phi) at (0,0) {$\varphi$};
      \node[prop] (psi) at (1.6,0) {$\psi$};
      \node[left=0.5mm of phi] {Rename};
      \node[right=0.5mm of psi] {ROB};
      \draw[->] (phi) to[bend left=30] (psi);
      \draw[->, dashed] (psi) to[bend left=30] (phi);
    \end{tikzpicture}
    \caption{Proof graph.}
    \label{fig:rob-rename-proof-graph}
  \end{subfigure}
  \caption{A circular dependency in an OoO core. (a) The rename module and the ROB depend on each
    other. (b) A proof graph for (a): $\varphi$ states that rename never allocates a physical
    register in use, and $\psi$ states that the ROB frees only physical registers that no in-flight
    instruction uses. The dashed cross-cycle edge breaks the circular dependency.}
  \label{fig:cyclic-designs}
\end{figure}

As elaborated in \Cref{sec:compositional-challenge}, \mosaic{} needs to prevent circular reasoning
in the proof graph.
Naively, \mosaic{} could enforce this by simply not allowing any circular dependencies in the graph.
However, this prevents the proof of properties of modules that take input from each other.
Consider the same example in \Cref{fig:rob-rename-cycle},
where the rename module allocates physical registers consumed by the ROB,
and the ROB frees physical registers that are not used by any instructions.
Consider the following two properties:
\begin{itemize}
[leftmargin=*]
    \item $\varphi$: Rename does not re-allocate a register that is already in use
    \item $\psi$: ROB only releases registers that no in-flight instruction uses
\end{itemize}
Proving $\varphi$ holds for the rename module while blackboxing other parts requires a constraint on its input from the ROB, formulated as property $\psi$.
On the other hand, proving the ROB satisfies $\psi$ while blackboxing the rename module in turn requires that $\varphi$ holds for its input from the rename module.
An acyclic proof graph cannot express this proof.

To resolve this problem, \mosaic{} draws from the concept of
\emph{induction over time} introduced by McMillan's circular compositional
reasoning~\cite{mcmillan1999circular, mcmillan1998tomasulo}.
The key idea is to make assumptions only about previous cycles
and then prove the target property at the current cycle.
This induction resolves circular dependencies in a sound manner.

In this example, since $\varphi$ at cycle $t$ only depends on $\psi$ at cycle $t-1$,
\mosaic{} checks $\varphi$ at cycle $t$ assuming $\psi$ holds for cycles before $t$.
We call such an assumption a \emph{cross-cycle edge} (dashed in \Cref{fig:rob-rename-proof-graph}).
Such a cross-cycle assumption can be formulated as a 2-cycle property using a monitor,
where the monitor's state records whether the assumption holds for the last cycle.
We denote the property stated by such a monitor as $\mathit{crossCycle}(\cdot)$.
Then, considering the same example, checking $\varphi$ on the rename module with the cross-cycle assumption $\psi$ can be performed with the following query:
\begin{equation*}
    \modelcheck{\text{Rename}}{\assume{\mathit{crossCycle}(\psi)}, \assert{\mathit{\varphi}}}
\end{equation*}

\mosaic{}'s graph describes two types of assumptions:
one is called the \emph{same-cycle edge}, which covers every cycle up to and including the current cycle;
the other is the cross-cycle edge, which covers every previous cycle.
\mosaic{}'s proof graph guarantees no cyclic reasoning as long as same-cycle edges in the graph do not form a cycle.

\section{\mosaic{} Search Algorithm}\label{sec:algorithm}
We now describe \mosaic{}'s \proofgraph{} construction algorithm, starting from a high-level overview (\Cref{sec:algorithm_overview}), then stating further optimizations (\Cref{sec:optimizations}), and concluding with a complete walkthrough in \Cref{sec:search-details}.

\subsection{Overview}\label{sec:algorithm_overview}

We give a high-level overview of \mosaic{}'s \proofgraph{} search algorithm.
The key insight is that proof construction can be viewed as an incremental graph construction process, which consists of two major aspects:
(1) \mosaic{} uses LLM agents to suggest new nodes and edges that help prove an unproved node,
or to refine a node whose lemma is incorrect;
(2) \mosaic{} uses model checking or simulation to check whether the agent response is a valid proof increment or counterexample.
This way, \mosaic{} detects and corrects LLM-hallucinated proof steps early, before further agents build on top of them.

Concretely, \mosaic{} constructs the \proofgraph{} iteratively.
It starts from a \proofgraph{} that contains only the target, and repeats the following
\emph{step} until no unproved node remains.
In each step, \mosaic{} picks an unproved node, and calls an LLM agent to prove it.
The agent explores whether the node's lemma holds.
It inspects the counterexample encountered when model checking the lemma on the node's subsystem.
It then determines whether this counterexample is spurious; if so, it returns a subgraph that helps to \provide{} the lemma (and rules out the encountered spurious counterexamples).
It can also determine that the lemma is incorrect, and if so, return a counterexample that
violates it when simulated on the full design.
Each step ends in one of three cases.

(i) \emph{The agent returns a well-formed subgraph}. In this case,
\mosaic{} integrates the subgraph.
The integrated subgraph may itself have unproved nodes; \mosaic{} picks them in later steps.
(ii) \emph{The agent returns a subgraph that is not well-formed.}
\mosaic{} rejects the subgraph, leaves the \proofgraph{} unchanged, and queries the agent again.
(iii) \emph{The agent returns a counterexample} to the picked node's lemma.
\mosaic{} simulates the counterexample on the DUT, and discards it if the simulation does not
confirm it.
If the picked node is the target, \mosaic{} reports a confirmed counterexample as a bug.
Otherwise, the confirmed counterexample shows that the lemma is too strong: it rules out an
execution of the real design.
\mosaic{} then \emph{refines} the lemma, i.e., it asks another agent for a revised lemma that
allows the counterexample.
\mosaic{} marks both the refined node and its parents as unproved, since the refined lemma may
no longer \provide{} a parent's lemma.

We now walk through an example in which \mosaic{} proves a target property
(cf.~\Cref{fig:proof-graph-search}).
Step~1 illustrates case~(i).
\mosaic{} picks the target, and the agent proposes a well-formed subgraph with two new nodes.
\mosaic{} integrates the subgraph, in which only one node, denoted by $\psi_2$, remains
unproved.
Steps~2 and~3 illustrate case~(iii).
In step~2, \mosaic{} picks $\psi_2$, and the agent returns a counterexample, which \mosaic{}
confirms.
\mosaic{} refines $\psi_2$ to $\psi_2'$, and marks both $\psi_2'$ and its parent as unproved.
In step~3, \mosaic{} therefore picks the parent again and integrates a new subgraph for it, in
which $\psi_2'$ remains unproved.
Steps~4 and~5 illustrate case~(ii).
In step~4, \mosaic{} picks $\psi_2'$, and the agent proposes a new node such that the two nodes
each hold when assuming the other.
The two nodes depend on each other through same-cycle edges only, so the subgraph is not
well-formed, and \mosaic{} rejects it.
In step~5, \mosaic{} queries the agent again.
This time, the agent connects the two nodes with a cross-cycle edge.
The subgraph is well-formed, so \mosaic{} integrates it.
No unproved node remains, which completes the proof of the target.

\usetikzlibrary{fit}
\definecolor{mosaicRed}{RGB}{180,45,40}
\definecolor{mosaicTeal}{RGB}{0,125,120}
\tikzset{
  pg/.style={draw, circle, fill=white, inner sep=0pt, minimum size=3.8mm, font=\tiny},
  pg open/.style={pg, draw=mosaicRed, fill=mosaicRed!25},
  pg target/.style={double, double distance=0.6pt},
  pg box/.style={draw=black!45, rounded corners=2pt, inner sep=0.9mm},
  pg cex/.style={draw=mosaicRed, text=mosaicRed, rounded corners=2pt, font=\scriptsize,
    inner sep=0.9mm},
  pg mark/.style={font=\small\bfseries, inner sep=0.3pt, anchor=south east},
}
\DeclareRobustCommand{\pgnodeopen}{\tikz[baseline=-0.6ex, line width=0.5pt]
  \node[pg open, minimum size=1.6ex] {};}
\DeclareRobustCommand{\pgnodedone}{\tikz[baseline=-0.6ex, line width=0.5pt]
  \node[pg, minimum size=1.6ex] {};}
\DeclareRobustCommand{\pgaccept}{{\color{mosaicTeal}\boldmath$\checkmark$}}
\DeclareRobustCommand{\pgreject}{{\color{mosaicRed}\boldmath$\times$}}
\begin{figure*}[t]
  \centering
  \tikzset{>={Stealth[length=1.2mm]}, x=0.62cm, y=0.5cm}
  \captionsetup[subfigure]{justification=centering, singlelinecheck=false}
  \newcommand{\pgframe}[1]{%
    \path[use as bounding box] (-0.4,0.95) rectangle (#1+0.45,-3.05);}
  \newcommand{\pgchain}[3]{%
    \node[pg, pg target] (phi) at (0,0) {$\varphi$};
    \node[#1] (p1) at (1,0) {$\psi_1$};
    \node[#2] (p2) at (2,0) {#3};
    \draw[->] (p1) -- (phi);
    \draw[->] (p2) -- (p1);}
  \newcommand{\pgtop}{%
    \node[pg, pg target] (phi) at (0,0) {$\varphi$};
    \node[pg] (p1) at (1,0) {$\psi_1$};
    \node[pg] (p2) at (2,0.5) {$\psi_3$};
    \draw[->] (p1) -- (phi);
    \draw[->] (p2) -- (p1);}
  \newcommand{\pgpair}[3]{%
    \node[#2] (q3) at (2,#1) {$\psi_2'$};
    \node[#2] (q4) at (3.3,#1) {$\psi_4$};
    \draw[->] (q4) to[bend right=35] (q3);
    \draw[->, #3] (q3) to[bend right=35] (q4);}
  \newcommand{\pgproposal}[2]{%
    \node[pg box, fit=#1] (box) {};
    \node[pg mark] at (box.north east) {#2};}
  \begin{subfigure}[t]{2.5cm}
    \centering
    \begin{tikzpicture}[line width=0.5pt]
      \pgframe{2}
      \node[pg open, pg target] at (0,0) {$\varphi$};
      \node[pg, pg target] (q0) at (0,-1.9) {$\varphi$};
      \node[pg] (q1) at (1,-1.9) {$\psi_1$};
      \node[pg open] (q2) at (2,-1.9) {$\psi_2$};
      \draw[->] (q1) -- (q0);
      \draw[->] (q2) -- (q1);
      \pgproposal{(q0)(q2)}{\pgaccept}
    \end{tikzpicture}
    \caption{Step 1:\\accepted.}
  \end{subfigure}\hfill
  \begin{subfigure}[t]{2.5cm}
    \centering
    \begin{tikzpicture}[line width=0.5pt]
      \pgframe{2}
      \pgchain{pg}{pg open}{$\psi_2$}
      \node[pg cex] at (2,-1.5) {CEX};
      \node[font=\scriptsize, anchor=east, inner sep=1pt] at (1.62,-2.5) {refine to};
      \node[pg open] at (2,-2.5) {$\psi_2'$};
    \end{tikzpicture}
    \caption{Step 2:\\CEX confirmed.}
  \end{subfigure}\hfill
  \begin{subfigure}[t]{2.5cm}
    \centering
    \begin{tikzpicture}[line width=0.5pt]
      \pgframe{2}
      \pgchain{pg open}{pg open}{$\psi_2'$}
      \node[pg] (q1) at (1,-1.9) {$\psi_1$};
      \node[pg] (q2) at (2,-1.4) {$\psi_3$};
      \node[pg open] (q3) at (2,-2.4) {$\psi_2'$};
      \draw[->] (q2) -- (q1);
      \draw[->] (q3) -- (q1);
      \pgproposal{(q1)(q2)(q3)}{\pgaccept}
    \end{tikzpicture}
    \caption{Step 3:\\accepted.}
  \end{subfigure}\hfill
  \begin{subfigure}[t]{2.9cm}
    \centering
    \begin{tikzpicture}[line width=0.5pt]
      \pgframe{3.3}
      \pgtop
      \node[pg open] (p3) at (2,-0.5) {$\psi_2'$};
      \draw[->] (p3) -- (p1);
      \pgpair{-1.9}{pg}{}
      \pgproposal{(q3)(q4)}{\pgreject}
    \end{tikzpicture}
    \caption{Step 4:\\rejected, circular.}
  \end{subfigure}\hfill
  \begin{subfigure}[t]{2.9cm}
    \centering
    \begin{tikzpicture}[line width=0.5pt]
      \pgframe{3.3}
      \pgtop
      \node[pg open] (p3) at (2,-0.5) {$\psi_2'$};
      \draw[->] (p3) -- (p1);
      \pgpair{-1.9}{pg}{densely dashed}
      \pgproposal{(q3)(q4)}{\pgaccept}
    \end{tikzpicture}
    \caption{Step 5:\\accepted.}
  \end{subfigure}\hfill
  \begin{subfigure}[t]{2.9cm}
    \centering
    \begin{tikzpicture}[line width=0.5pt]
      \pgframe{3.3}
      \pgtop
      \pgpair{-0.5}{pg}{densely dashed}
      \draw[->] (q3) -- (p1);
    \end{tikzpicture}
    \caption{Final graph.}
  \end{subfigure}
  \caption{\mosaic{}'s search for a \proofgraph{}. Steps 1--5 show the \proofgraph{} at the start
    of the step (top). The bottom shows the agent's result for one unproved node: a boxed subgraph,
    which \mosaic{} accepts (\pgaccept) or rejects (\pgreject), or a counterexample (CEX). The
    double circle marks the target. \mosaic{} has proved white nodes (\pgnodedone) and has not
    yet proved red nodes (\pgnodeopen). Edges point from child to parent, where solid edges are
    same-cycle edges, and dashed edges are cross-cycle edges.
    }
  \label{fig:proof-graph-search}
\end{figure*}
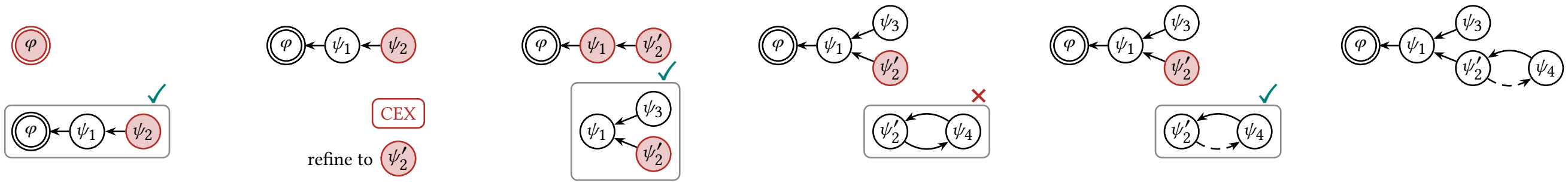

\subsection{Optimizations}\label{sec:optimizations}
This section describes five optimizations implemented in \mosaic{} that increase search efficiency:
combining model-checking strategies, shared proof exploration, set-cover pruning, combining local and global search, and a counterexample refinement fast path.

\begingroup
\emergencystretch=1em
\paragraph{Combining Model Checking Strategies.}\label{sec:engines}
Model-checking engines such as $k$-induction and IC3 are complementary. For some properties, $k$-induction succeeds while IC3-based engines time out.
For example, we found that $k$-induction outperforms IC3 for properties about ring-like
structures such as the ROB.

Monolithic provers can exploit this by running multiple model-checking engines
independently in parallel and accepting the first conclusive result.
However, to prove the property, at least one engine must still complete the whole proof by itself.

The \proofgraph{} lets \mosaic{} exploit the complementary nature of model-checking
approaches even within one compositional proof.
\mosaic{} checks each node's lemma separately, so different engines can prove different
lemmas of the same \proofgraph{}.
For each model-checking query, \mosaic{} runs a $k$-induction engine, a BMC engine, and an
IC3-based engine in parallel.
It accepts the first unbounded proof or the first counterexample that any engine returns.

\par
\endgroup

\paragraph{Shared Proof Structure and Concurrent Exploration.}\label{sec:shared}
Often verification engineers want to prove more than one target at the same time. Proofs for different targets of the same design can share intermediate lemmas, since
they might rely on the same architectural facts.
\mosaic{} exploits this by exploring multiple targets simultaneously in one shared proof
graph (\emph{shared exploration}), so that it derives a shared subgraph once for all targets
that need it.
Because unproved nodes can be explored independently, \mosaic{} starts multiple workers in parallel, giving each agent a snapshot of the current \proofgraph{}.
When selecting the next node to work on ($\mathit{pickNode}$), \mosaic{} prioritizes targets that are heuristically closest to proven, for example ones with fewest open nodes in their subgraph.
If another worker modifies a referenced node while an agent is running, \mosaic{} rejects the proposal and leaves the graph unchanged.

\paragraph{Pruning Proposals by Set Cover.}\label{sec:prune}

Redundant lemmas increase proof effort because \mosaic{} must prove each added lemma,
and proving it may require further decomposition or refinement.
Recall that when proving a property (i.e., the parent node),
an agent proposes lemmas (i.e., child nodes) such that the parent node is established when assuming these child nodes.
The child nodes may be redundant,
since it might be sufficient to establish the parent node by only assuming a subset of the child nodes.
\mosaic{} prunes the current graph after each graph extension.

This pruning proceeds in two steps.
First, for each \provide{ed} node, \mosaic{} uses simulation and a minimum set-cover
formulation to select a candidate subset of its direct children.
It removes the other child edges only after model checking confirms that the subset
still \provide{es} the parent.
Second, \mosaic{} removes the orphan nodes that are neither the target property nor used to establish any parent.

\paragraph{Combining Local and Global Graph Search.}\label{sec:coalesce}
\mosaic{}'s search as described so far is \emph{local}: in each step, \mosaic{} picks one
unproved node, and an agent proposes lemmas that block the spurious counterexamples that the
model checker reports for this node (cf.~\Cref{sec:algorithm_overview}).
However, the counterexamples of one node sometimes do not provide enough information to find
these lemmas, or separate local steps may accumulate bloated subgraphs over large subsystems.
\mosaic{} therefore adds a \emph{global search} (coalescing) step, in which it gathers the open frontier and
asks the agent to (1) group nodes whose lemmas are violated by similar counterexamples or share a common root cause, and
(2) propose cleaner, shared lemmas, often on smaller sub-module subsystems, that \provide{} a whole group.
Global search costs more than local search, so \mosaic{} runs one global search step after a fixed number of local steps.

\paragraph{Refinement Fast Path.}
A counterexample that refutes a node $n$'s lemma may also refute the lemmas of other nodes in the graph, e.g., $n$'s parents. Therefore, \mosaic{} simulates each confirmed counterexample $\cex{}$ on other nodes in the graph as well, to gather more refinement candidates without more agent calls.

\subsection{Search Algorithm Details}\label{sec:search-details}
Algorithms~\ref{alg:main}--\ref{alg:check-node} describe \mosaic{}'s search algorithm.
We mark agent calls as subprocedures in \agentcall{red boxes}.

\paragraph{Inputs and outputs.}
\mosaic{} takes as input the design under test $D$,
a predefined set of subsystems $\mathcal{Z}$,
one or more target properties $\varphi_k$, each with a subsystem $Z_k$ to state and prove it,
and a search budget.
The verification engineer picks the subsystems in $\mathcal{Z}$ so that they group together
modules that often need to be reasoned about together,
but keeps each subsystem small enough that a model-checking query on it alone can terminate.
\mosaic{} returns a complete \proofgraph{} when every node is \provide{ed}, a validated counterexample trace when a target is refuted, or a partial \proofgraph{} (a \emph{conditional proof}) if the search budget expires.

\paragraph{Proof graph.}
We formalize \mosaic{}'s \proofgraph{} $G$ as a directed graph with labeled edges.
Each node $n$ stores a property $\nodelemma{n}$,
the subsystem $\nodesubsystem{subsystem}{n}$ on which to prove the property,
and a proof flag $\nodeproved{n}$ indicating whether the node is \provide{ed}.

Edges represent assume-assert relations between nodes, denoted as $c \xrightarrow{\ell} n$,
where $\ell \in \qty{\textsf{same-cycle}, \textsf{cross-cycle}}$ indicates the type of assumption.
We say node $c$ is a child of node $n$, and $n$ is a parent of $c$, if the edge is in the graph.
Node $n$ is \provide{ed} if $\nodelemma{n}$ can be proved when assuming all children of $n$.

\paragraph{Main loop.}
\Cref{alg:main} states \mosaic{}'s pseudocode (shown sequentially for clarity; in practice, \mosaic{} runs multiple workers concurrently against graph snapshots as described in \Cref{sec:shared}).
\mosaic{} initializes the \proofgraph{} $G$ with one unproved node per target-subsystem pair,
then starts the main search loop as described in \Cref{sec:algorithm_overview}, including optimizations.

In each iteration while unproved nodes remain and budget is available, \mosaic{} first chooses between local and global search.
\mosaic{} integrates a subgraph with $\mathit{replaceSubgraph}$, which replaces the picked
node's children with the subgraph and drops the nodes that no longer help to \provide{} a target.
To guard against hallucinated agent results, \mosaic{} keeps a revised lemma only if it allows
the counterexample, and changes $G$ only if $\mathit{proveGraph}$ finds the resulting graph
well-formed.
\mosaic{} then prunes this graph (\Cref{sec:prune}).
If the search budget expires while unproved nodes remain, \mosaic{} returns the current graph as a conditional proof.

\paragraph{ProveGraph.}
\Cref{alg:check} describes $\mathit{proveGraph}$,
which checks whether a candidate \proofgraph{} is well-formed,
and if so, returns the candidate with the $\mathit{proved}$ flag set for each \provide{ed} node.
Specifically, well-formedness requires that the \proofgraph{} should
cover all targets and have no circular path among same-cycle edges
to avoid unsound reasoning.
\mosaic{} also requires that each node and its children only state their lemma
using signals of the node's subsystem (\Cref{alg:check-node}).
This is because when \mosaic{} checks whether a node is \provide{ed},
it assumes its children's lemmas, and checks its lemma on its subsystem with other parts of the design blackboxed.
To improve efficiency during search, \mosaic{} caches the model checking results generated by previous calls to $\mathit{proveGraph}$:
if a node and its children are unchanged since the last call, \mosaic{} reuses the cached checking results to set $\mathit{proved}$.
At the end of a run, the TCB re-certifies the proof cones of all fully proved targets from scratch without relying on search-time caches.

\begin{algorithm}[t]
\caption{\textit{Solve}}\label{alg:main}
\small
\begin{algorithmic}[1]
\Require
    Design under test $D$;
    predefined subsystems $\mathcal{Z}$;
    targets $(\varphi_k,Z_k)$, $k = 1, \dots, m$ with $m \ge 1$ and $Z_k \in \mathcal{Z}$;
    search budget
\State $G \gets$ one node $(\varphi_k,Z_k)$ per target, each with $\mathit{proved}=\textsc{False}$; no edges
\State $i \gets 0$
\While{some node $u$ of $G$ has $\nodeproved{u}=\textsc{False}$ \textbf{and} budget remains}
    \State $i \gets i+1$
    \If{$\mathit{searchMethod}(i, G) = \textsc{Local}$}
        \State $n \gets \mathit{pickNode}(G)$
        \Match{$\agentcall{tryProve}(n, G, D, \mathcal{Z})$}
            \Case{$\textsc{Subgraph}(\hat{G})$}
                \State $G' \gets \mathit{replaceSubgraph}(G,n,\hat{G})$
                \If{$\mathit{proveGraph}(G', \mathcal{Z}, \text{targets}) = \textsc{Some}(G_p)$}
                    \State $G \gets \mathit{prune}(G_p)$
                \EndIf
            \EndCase
            \Case{$\textsc{Cex}(\cex)$}
                \If{simulating $\cex$ on $D$ satisfies $\nodelemma{n}$}
                    \textbf{continue}
                \EndIf
                \If{$n$ is a target}
                    \State \Return $\textsc{Bug}(n, \cex)$
                \EndIf
                \State $\psi \gets \agentcall{refineLemma}(n, \cex, G, D, \mathcal{Z})$
                \If{simulating $\cex$ on $D$ satisfies $\psi$}
                    \State $G' \gets (G \text{ with } \nodelemma{n} \gets \psi)$
                    \If{$\mathit{proveGraph}(G', \mathcal{Z}, \text{targets}) = \textsc{Some}(G_p)$}
                        \State $G \gets \mathit{prune}(G_p)$
                    \EndIf
                \EndIf
            \EndCase
        \EndMatch
    \Else
        \State $G' \gets \agentcall{globalSearch}(G, D, \mathcal{Z})$
        \If{$\mathit{proveGraph}(G', \mathcal{Z}, \text{targets}) = \textsc{Some}(G_p)$}
            \State $G \gets \mathit{prune}(G_p)$
        \EndIf
    \EndIf
\EndWhile
\If{every node $u$ of $G$ has $\nodeproved{u}=\textsc{True}$}
    \State \Return $\textsc{Proof}(G)$
\Else
    \State \Return $\textsc{ConditionalProof}(G)$
\EndIf
\end{algorithmic}
\end{algorithm}

\begin{algorithm}[t]
\caption{\textit{proveGraph}}\label{alg:check}
\small
\begin{algorithmic}[1]
\Require Graph $G$;
    predefined subsystems $\mathcal{Z}$;
    targets
\If{Nodes of $G$ do not contain all targets\\
    or same-cycle edges in $G$ form a circular path}
    \State \Return \textsc{None}
\EndIf
\ForAll{$n\in G$}
    \Match{$\mathit{checkNode}(G, \mathcal{Z}, n)$}
        \Case{\textsc{IllFormed}} \Return \textsc{None}
        \EndCase
        \Case{\textsc{Proved}} $\nodeproved{n} \gets \textsc{True}$
        \EndCase
        \Case{\textsc{Unproved}} $\nodeproved{n} \gets \textsc{False}$
        \EndCase
    \EndMatch
\EndFor
\State \Return $\textsc{Some}(G)$
\end{algorithmic}
\end{algorithm}

\begin{algorithm}[t]
\caption{\textit{checkNode}}\label{alg:check-node}
\small
\begin{algorithmic}[1]
\Require Graph $G$; subsystems $\mathcal{Z}$; node $n \in G$
\State $X \gets \left(\qty{\nodelemma{c}: (c \xrightarrow{\textsf{same-cycle}} n) \text{ is an edge in } G}\right.$\\
    $\cup \left.\qty{\mathit{crossCycle}(\nodelemma{c}): (c \xrightarrow{\textsf{cross-cycle}} n) \text{ is an edge in } G}\right)$
\State $Z \gets \nodesubsystem{subsystem}{n}$
\If {$Z \not\in \mathcal{Z}$
    or $\nodelemma{n}$ reads a signal $\not\in Z$\\
    or there exists $\psi \in X$ that reads a signal $\not \in Z$}
    \State \Return \textsc{IllFormed}
\EndIf
\State $r\gets \modelcheck{Z}{\assume{\bigwedge_{\psi\in X}\psi}, \assert{\nodelemma{n}}}$
\If{$r = \textsc{Proved}$} \Return \textsc{Proved}
\Else ~ \Return \textsc{Unproved}
\EndIf
\end{algorithmic}
\end{algorithm}

\section{Implementation}\label{sec:agents}
We now describe \mosaic{}'s implementation: first \mosaic{} itself, then the agent.
\subsection{\mosaic{}}\label{sec:impl}

We implemented \mosaic{} in \mosaickloc{}k lines of Python.
The TCB, the code that validates proof graphs, builds model-checking queries, and manages the model checker, spans \tcbkloc{}k of these lines.
We implemented \mosaic{} to verify designs described through SystemVerilog.
\mosaic{} uses the open-source rIC3~\cite{su2025ric3} model checking suite. For each model-checking query, \mosaic{} compiles the design with Yosys~\cite{wolf2026yosys} into a BTOR2 model~\cite{niemetz2018btor2}, which it then passes to rIC3.
Yosys and rIC3 are therefore part of the TCB.

For the remainder of this section, we describe in more detail how we implemented
\mosaic{}'s monitors, model-checking queries, and counterexample validation.

\paragraph{Monitors.}
\mosaic{} implements monitors using SystemVerilog's \texttt{bind} statement,
which allows a monitor to access the internal signals
of a target design module without modifying the design's RTL files.
\mosaic{} integrates a lemma into its monitor by encoding the lemma as a single-bit signal, called
\texttt{holds}.
The lemma requires that \texttt{holds} is true in every clock cycle after reset.

\mosaic{} must ensure that a monitor only reads a design's signals and does not modify them, since agents write the monitors.
\mosaic{} therefore performs static analysis on the monitors, accepting a monitor only if all its ports are inputs, the initial state is fixed and it does not contain statements such as \texttt{assume} or \texttt{force}.

To check a node, \mosaic{} issues the following model checking query: \texttt{assert} the \texttt{holds} signal of a target node's lemma, and have one \texttt{assume} for each child's monitor's \texttt{holds} signal. How \mosaic{} does this assume depends on whether we encountered a same-cycle or cross-cycle edge. For a child on a same-cycle edge, \mosaic{} assumes the child's \texttt{holds} signal directly.

For a child on a cross-cycle edge, \mosaic{} assumes the child's lemma only at earlier clock cycles (cf.~Section~\ref{sec:proof-graph}).
\mosaic{} therefore adds a register that delays the child's \texttt{holds} signal by one clock
cycle, and assumes the output of this register.
In the first clock cycle after reset, the register holds the child's \texttt{holds} signal
from the reset cycle, where the child's lemma makes no claim, so \mosaic{} does not assume anything.

\paragraph{Model checking.}
To blackbox a module, \mosaic{} uses Yosys to replace each of the module's outputs with an unconstrained input,
which is allowed to take any value in every cycle. This overapproximates the actual design (cf.~Section~\ref{sec:background}).
For each call of $\modelcheck{}{\cdot}$,
\mosaic{} runs three rIC3 engines in parallel
(cf.~Section~\ref{sec:engines}).
The node remains unproved unless an unbounded engine proves its lemma before the timeout.

\mosaic{} uses simulation to validate a counterexample that an agent claims refutes a lemma.
When an agent claims to have found a counterexample to a lemma, it needs to return a program.
\mosaic{} simulates the full design executing this program, together with the lemma's monitor,
using Verilator~\cite{snyder2026verilator}.
\mosaic{} uses the same simulation to check that a refined lemma does not block a
counterexample.
Because simulation is used only for refutations and lemma refinement, Verilator is outside the proof-soundness TCB.

\subsection{Agent Implementation}

We now describe how \mosaic{} implements its agentic subprocedures
\agentcall{tryProve}, \agentcall{refineLemma}, and \agentcall{globalSearch}.
\mosaic{} supports the agent with (a) prompts that
guide its search procedure,
and (b) tools that let it inspect counterexamples and IC3-generated lemmas.

\paragraph{Prompt.}
Besides the inputs provided to agent calls described in \Cref{alg:main},
\mosaic{} also supplies the agent with counterexamples found by model checkers,
and other data such as clauses in IC3's frames.

\mosaic{}'s prompts instruct the agent to work in two stages: \emph{explore} and \emph{propose}.
During exploration, the agent inspects counterexamples and the RTL, writes candidate monitors,
and tests them with the tools described below.
If the agent suspects a real violation, it uses simulation and bounded model checking to
construct a concrete program that triggers the violation.

Once the agent is done with exploration, it moves on to propose either a candidate subgraph
that should prove $n$ but does not have to (incremental progress is also accepted), or a
concrete program that the agent claims shows node $n$ to be false.

\paragraph{Tools.}
\mosaic{} provides the agent with tools to derive and test lemmas using evidence from the
RTL and the model checker.
The agent can read and search the design's RTL source files and every lemma already in the provided
\proofgraph{}.
The agent can submit a model checking query on a subsystem and retrieve its result, i.e., a
proof, a counterexample, or a timeout.
The agent can display a counterexample retrieved by the model checker as a cycle-by-cycle table of signal names and
values.
The agent can inspect the clauses in IC3's frames after a timeout, which gives it a starting
point for further RTL inspection (cf.~Section~\ref{sec:model-checking}).
To confirm whether a counterexample is spurious, the agent can simulate a program on the full design.

\paragraph{Isolation.}
\mosaic{} isolates each agent so that the agent cannot tamper with the design or the
\proofgraph{} to fake a proof.
Each agent runs in a sandbox that contains copies of the design sources and of the
\proofgraph{}, together with the other inputs of the agent call.
The agent can run model checking queries and simulations only through the tools above, and
it cannot execute other programs and does not have shell access.
The agent can change only files in its sandbox, so it cannot modify \mosaic{}'s design
sources, the TCB, or the \proofgraph{}.
The TCB reads only the agent's answer from the sandbox, which can be either a proposed subgraph, a refined lemma,
or a counterexample program.
The TCB recomputes every proof result by running its own model checking queries (cf.~Section~\ref{sec:algorithm}).

\paragraph{Model.}
\mosaic{} runs all agent calls (\agentcall{tryProve}, \agentcall{refineLemma}, and \agentcall{globalSearch}) on Claude Opus~5.5~\cite{anthropic2026models}.

\section{Evaluation}\label{sec:eval}

We evaluate the following research questions.

\begin{itemize}
    \item[\textbf{RQ1}] Can \mosaic{} prove designer assertions on a large out-of-order core that are out of reach of monolithic model checking and existing LLM-based verification tools?
    \item[\textbf{RQ2}] What is \mosaic{}'s search cost, how often does the proof checker reject agent proposals, and how much do \mosaic{}'s search optimizations contribute?
    \item[\textbf{RQ3}] Why does compositional reasoning succeed where monolithic model checking stalls, and what value do conditional proofs and counterexample refutations provide?
\end{itemize}

\subsection{Experimental Setup}\label{sec:eval_setup}

\paragraph{Design under test.}
We evaluate \mosaic{} on the Mega configuration of BOOM~\cite{zhao2020sonicboom}, a 4-wide superscalar out-of-order RISC-V core (MegaBOOM), with the FPU disabled and attached to a simple TileLink memory model that we map as cacheable. Its RTL spans \dutloc{} lines of SystemVerilog across \dutfiles{} files and holds \dutstate{} bits of state. We evaluate the BoomCore as part of a system-on-chip that includes an iCache, dCache, and a page-table walker (PTW).
We configured \mosaic{} so that each allowed subsystem consists of at most 7 SystemVerilog modules, and we include the mapping between BOOM's RTL modules and Chisel modules in the agent prompt.

\paragraph{Targets.}
To evaluate \mosaic{}, we use the assertions that BOOM's designers wrote in BOOM's source code~\cite{zhao2020sonicboom}.
Each assertion refers only to signals of one module, but can depend on the rest of the core to hold.
Out of all designer assertions, we first filtered out those that a single model-checking call proves on their own module with the rest of the core blackboxed, since they need no decomposition and give no insight into \mosaic{}.
We also filtered out assertions about the FPU, which we disabled.

This leaves \assertnonlocal{} \emph{non-local} targets: \targetslsu{} in the load-store unit (LSU),
\targetscore{} in the top-level core module, \targetsrob{} in the ROB, \targetsdcache{} in the
data cache, \targetsicache{} in the instruction cache, and \targetsregfile{} in the integer register
file.

\paragraph{Baselines.}
We compare against (1) monolithic IC3 as implemented in rIC3~\cite{su2025ric3}, run on the full DUT with nothing blackboxed, in both its default configuration and a configuration we tuned for MegaBOOM by disabling preprocessing (which we found ineffective on this design); and (2) CIll~\cite{su2026cill}, a state-of-the-art LLM-based functional verification tool that uses LLMs to suggest invariants for monolithic IC3 without decomposition.

\paragraph{Budget.}
We gave monolithic rIC3 \monobudgeth{}\,h of wall-clock time per assertion on the entire MegaBOOM (300\,h total across all \assertnonlocal{} targets); each query peaked at \pdrmem{} of memory.
We gave CIll \cillbudgeth{}\,h per assertion and, due to machine memory limits, restricted it to \cillmemgb{}\,GB of RAM. We found that running CIll for more than than \cillbudgeth{}\,h on MegaBOOM was unfeasible, it hit memory limits before it ran out of time.
We gave \mosaic{} a \mosaicbudgeth{}\,h budget across all targets with a limit of  \searchlanes{} concurrent Claude Opus~5.5 agents~\cite{anthropic2026models}.
Allocating a 35 minute time period for final verification brought active search time to \searchactiveh{}\,h, while the actual final certification took \finalcheckm{}\,min (\finalchecks{}\,s) from-scratch (\searchwallh{}\,h total wall time; \searchh{}\,h summed across concurrent calls, Table~\ref{tab:stages}).

\subsection{Comparison with Monolithic Approaches}\label{sec:eval_compare}

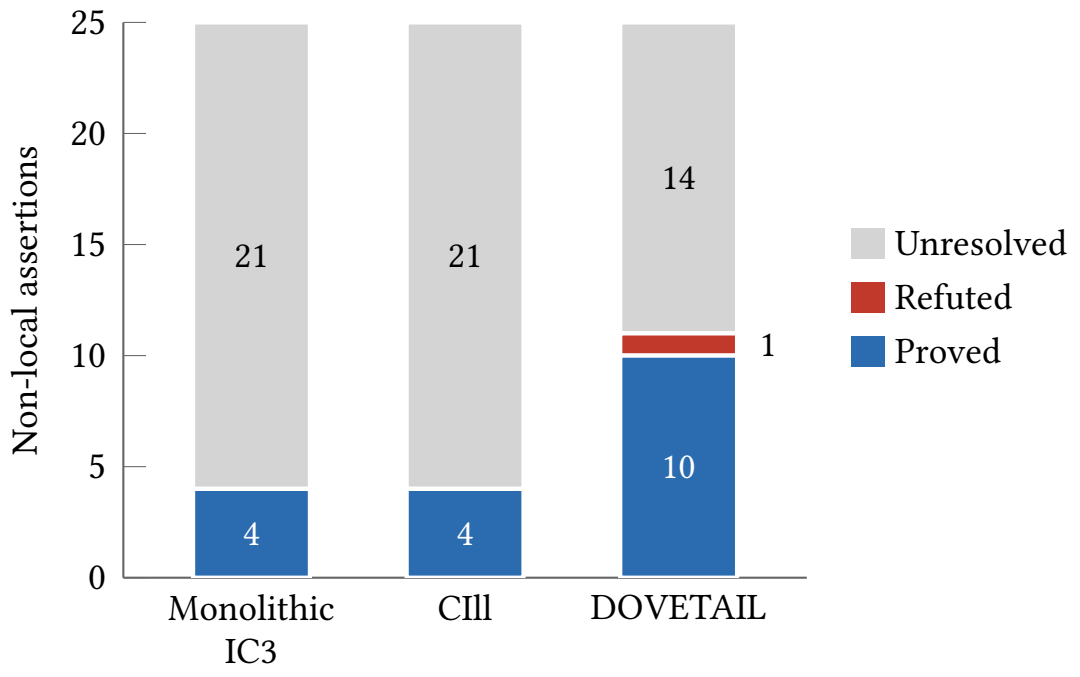
\begin{figure}[t]
    \centering
    \begin{tikzpicture}
\begin{axis}[
  mosaic base,
  width=0.72\figwidth, height=0.62\figwidth,
  ybar stacked, bar width=22pt,
  ymin=0, ymax=\assertnonlocalraw,
  ytick={0,5,10,15,20,\assertnonlocalraw},
  ylabel={Non-local assertions},
  symbolic x coords={Mono,Cill,Mosaic},
  xtick=data, xticklabels={Monolithic\\IC3, CIll, \mosaic{}},
  x tick label style={font=\footnotesize, align=center},
  enlarge x limits=0.3,
  axis x line*=bottom, axis y line*=left,
  every axis plot/.append style={draw=white, line width=0.8pt},
  legend style={at={(1.04,0.5)}, anchor=west, legend cell align=left},
  legend image code/.code={\draw[#1, draw=none] (0cm,-0.08cm) rectangle (0.22cm,0.12cm);},
  reverse legend,
]
  \addplot[fill=mosaic]      coordinates {(Mono,\monoprovedraw) (Cill,\cillprovedraw)
    (Mosaic,\mosaicprovedraw)};
  \addlegendentry{Proved}
  \addplot[fill=iq]          coordinates {(Mono,0) (Cill,0) (Mosaic,\mosaicrefutedraw)};
  \addlegendentry{Refuted}
  \addplot[fill=monolight]   coordinates {(Mono,\monounresolvedraw)
    (Cill,\fpeval{\assertnonlocalraw - \cillprovedraw}) (Mosaic,\mosaicunresolvedraw)};
  \addlegendentry{Unresolved}

  \coordinate (m1) at (axis cs:Mono,\fpeval{\monoprovedraw/2});
  \coordinate (m3) at (axis cs:Mono,\fpeval{\monoprovedraw + \monounresolvedraw/2});
  \coordinate (s1) at (axis cs:Mosaic,\fpeval{\mosaicprovedraw/2});
  \coordinate (c1) at (axis cs:Cill,\fpeval{max(\cillprovedraw/2, 1)});
  \coordinate (c3) at (axis cs:Cill,
    \fpeval{\cillprovedraw + (\assertnonlocalraw - \cillprovedraw)/2});
  \coordinate (s2) at (axis cs:Mosaic,\fpeval{\mosaicprovedraw + \mosaicrefutedraw/2});
  \coordinate (s3) at (axis cs:Mosaic,
    \fpeval{\mosaicprovedraw + \mosaicrefutedraw + \mosaicunresolvedraw/2});
\end{axis}
\begin{scope}[font=\footnotesize]
  \node[text=white] at (m1) {\monoproved};
  \node             at (m3) {\monounresolved};
  \node[text=white] at (s1) {\mosaicproved};
  \node[text=white] at (c1) {\cillproved};
  \node             at (c3) {\cillunresolved};
  \node             at (s3) {\mosaicunresolved};
  \node[anchor=west, xshift=12pt] at (s2) {\mosaicrefuted};
\end{scope}
\end{tikzpicture}
    \caption{Outcome of monolithic IC3, CIll, and \mosaic{} on the \assertnonlocal{} non-local
    designer assertions. \mosaic{} proves an assertion when every node of its proof graph is
    proved and re-certified from scratch by the TCB. An assertion is unresolved if the tool
    neither proves nor refutes it within its budget.}
    \label{fig:results}
\end{figure}

We first compare \mosaic{} with monolithic model checkers. Figure~\ref{fig:results} depicts our results.

Of the \assertnonlocal{} non-local assertions, monolithic rIC3 proves \monoproved{}, timing out after \monobudgeth{}\,h on the remaining \monounresolved{}. CIll proves the same \cillproved{} assertions and times out on the rest.
\mosaic{} fully proves and certifies all \monoproved{} assertions proved by rIC3 and CIll plus 6 more, for a total of \mosaicproved{} fully proved assertions, 2.5$\times$ the monolithic baselines (Figure~\ref{fig:results}).
All \mosaicproved{} full proofs finish within \cumlastfullh{}\,h of wall-clock time (9 of the \mosaicproved{} within \cumninefullh{}\,h).
We analyze one assertion on which monolithic IC3 stalls while \mosaic{} proves it in seconds per node in Section~\ref{casestudy:full}.

Of the remaining \evnum{\assertnonlocalraw - \mosaicprovedraw} assertions, \mosaic{} refutes \mosaicrefuted{} via a concrete counterexample program simulated on the full design (Section~\ref{casestudy:bug}).
Of the \mosaicunresolved{} unresolved assertions, \mosaiccondproved{} have their target node itself proved under supporting lemmas (a \emph{conditional proof}; Section~\ref{casestudy:cond}), while \mosaicnocond{} remain undetermined.

\resultbox{RQ1}{\mosaic{} fully proves and refutes, via a concrete counterexample, non-local designer assertions on which both monolithic rIC3 and CILL time out.}

\subsection{\mosaic{}'s Search}\label{sec:eval_search}

\paragraph{Time and cost breakdown.}
Table~\ref{tab:stages} breaks down where \mosaic{} spends its time, summed across all \searchlanes{} concurrent workers.
Total summed compute across the run is \searchh{}\,h (less than the 300\,h given to monolithic rIC3): \tryproveh{}\,h in \tryprovecalls{} \texttt{tryProve} agent calls, \checkh{}\,h in \checkq{} \texttt{proveGraph} TCB queries, and \otherh{}\,h in \coalescecalls{} \texttt{globalSearch} calls and \refinecalls{} \texttt{refineLemma} call (the agents tended to catch mistakes in their lemmas before proposing them).
Within \texttt{proveGraph}, netlist construction (SystemVerilog to BTOR2 via Yosys) takes \checkbuildh{}\,h and solver execution takes \checksolveh{}\,h.
Inside \texttt{tryProve}, agents spend most of their time running \agentmcq{} sandbox model-checking queries (\agentmch{}\,h summed across parallel sandbox queries) to test candidate monitors before proposing them.
Total LLM API cost across the entire run is \$\apicostusd{} (about \$\apicostperassert{} per non-local target).
Re-certifying all \mosaicproved{} proved assertions from scratch in the TCB takes only \finalcheckm{}\,min (\finalchecks{}\,s).

\begin{table}[t]
\centering\footnotesize
\caption{Search time in hours, summed over \searchlanes{} concurrent workers. Count: agent calls
(\texttt{tryProve}), agent sandbox queries (MC), or checker model-checking queries
(\texttt{proveGraph}); other: \texttt{globalSearch} (\coalescecalls{} calls) and
\texttt{refineLemma} (\refinecalls{} call).}
\label{tab:stages}
\setlength{\tabcolsep}{3.5pt}
\begin{tabular}{@{}lrrrrrrr@{}}
\toprule
 & \multicolumn{2}{c}{agent (untrusted)} & \multicolumn{3}{c}{checker (TCB)} & & \\
\cmidrule(lr){2-3}\cmidrule(lr){4-6}
 & \texttt{tryProve} & MC & \texttt{proveGraph} & build & solve & other & total \\
\midrule
count    & \tryprovecalls & \agentmcq & \checkq &              &              &         & \\
time (h) & \tryproveh     & \agentmch & \checkh & \checkbuildh & \checksolveh & \otherh & \textbf{\searchh} \\
\bottomrule
\end{tabular}
\end{table}

\paragraph{Proof graphs.}
Table~\ref{tab:fullcost} summarizes the resulting proof graphs for all \mosaicproved{} fully proved assertions.
Individual proof sub-graphs are compact (\fullavgnodes{} nodes on average, \fullmaxnodes{} nodes maximum), and half of the \mosaicproved{} assertions finish in a single \texttt{tryProve} call.
Four of the \mosaicproved{} cones rely on cross-cycle edges to resolve circular or delayed dependencies, and six share intermediate lemmas with other targets in the shared proof graph.

\begin{table}[t]
\centering\footnotesize
\caption{Proof graphs of the \mosaicproved{} fully proved assertions: cone nodes, cross-cycle edges, nodes shared with other targets, agent calls, and wall-clock solve time (h).}
\label{tab:fullcost}
\setlength{\tabcolsep}{4pt}
\begin{tabular}{@{}lrrrrr@{}}
\toprule
assertion & nodes & cross-cycle & shared & calls & solve (h) \\
\midrule
\texttt{lsu\_dis\_ldq\_stq\_exclusive}    & \ftdisexclnodes  & \ftdisexclpast  & \ftdisexclshared  & \ftdisexclcalls  & \ftdisexclcloseh \\
\texttt{lsu\_ldq\_resp\_int\_xor\_fp}     & \ftrespintfpnodes & \ftrespintfppast & \ftrespintfpshared & \ftrespintfpcalls & \ftrespintfpcloseh \\
\texttt{core\_iresp\_int\_rtype}          & \ftirespnodes    & \ftiresppast    & \ftirespshared    & \ftirespcalls    & \ftirespcloseh \\
\texttt{lsu\_nonload\_nack\_uses\_stq}    & \ftnackstqnodes  & \ftnackstqpast  & \ftnackstqshared  & \ftnackstqcalls  & \ftnackstqcloseh \\
\texttt{mshr\_refill\_writeback\_has\_data} & \ftmshrwbnodes & \ftmshrwbpast   & \ftmshrwbshared   & \ftmshrwbcalls   & \ftmshrwbcloseh \\
\texttt{lsu\_exe\_req\_fires\_pipe}       & \ftexereqnodes   & \ftexereqpast   & \ftexereqshared   & \ftexereqcalls   & \ftexereqcloseh \\
\texttt{lsu\_mem\_xcpt\_fired\_prev}      & \ftxcptprevnodes & \ftxcptprevpast & \ftxcptprevshared & \ftxcptprevcalls & \ftxcptprevcloseh \\
\texttt{lsu\_mem\_xcpt\_ldq\_xor\_stq}    & \ftxcptxornodes  & \ftxcptxorpast  & \ftxcptxorshared  & \ftxcptxorcalls  & \ftxcptxorcloseh \\
\texttt{lsu\_ldq\_resp\_not\_hella}       & \ftldqhellanodes & \ftldqhellapast & \ftldqhellashared & \ftldqhellacalls & \ftldqhellacloseh \\
\texttt{lsu\_stq\_resp\_not\_hella}       & \ftstqhellanodes & \ftstqhellapast & \ftstqhellashared & \ftstqhellacalls & \ftstqhellacloseh \\
\bottomrule
\end{tabular}
\end{table}

\paragraph{Proposal quality and optimization impact.}
Across the \tryprovecalls{} \texttt{tryProve} calls, agents returned \proposals{} subgraph proposals and 2 counterexample programs.
\mosaic{} accepted \proposalsaccepted{} proposals (\proposalsproved{} proved the picked node immediately; \proposalspartial{} made partial progress) and rejected \proposalsrejected{}: only \proposalsstructural{} was refused as not well-formed, while \proposalsconflict{} were rejected due to our conflict resolution strategy during concurrent graph updates.
Each search optimization from Section~\ref{sec:optimizations} contributes measurably:
\begin{itemize}[leftmargin=*]
    \item \emph{Multi-engine portfolio:} Across the \pgproved{} proved nodes in the \assertnonlocal{}-target subgraph (\pgnodes{} nodes total), IC3 proved \pgicthree{} and $k$-induction proved \pgkind{} (33\%). Across all \checkq{} search queries, \checkprovedq{} were proved (\checkprovedicthree{} IC3, \checkprovedkind{} $k$-induction), \checkrefutedq{} were refuted (\checkrefutedbmc{} BMC, \checkrefutedicthree{} IC3, \checkrefutedkind{} $k$-induction), and \checktimeoutq{} timed out.
    \item \emph{Global search (coalescing):} Only \coalescecalls{} \texttt{globalSearch} calls (\coalesceh{}\,h total) applied \coalesceapplied{} proposals, adding \coalesceadded{} cleaner nodes while dropping \coalescedropped{} redundant or stalled nodes. Global search enabled the proofs of two LSU assertions by replacing a difficult to prove 16-node graph about the DCache with lemmas on sub-module subsystems (\texttt{BranchKillableQueue} and \texttt{BoomMSHRFile}) that proved in seconds, and simplified three other proved LSU cones from 17 nodes to 4 shared invariants.
\end{itemize}

\resultbox{RQ2}{\mosaic{} completes all \mosaicproved{} full proofs in \cumlastfullh{}\,h at an API cost of \$\apicostusd{}. Only \proposalsstructural{} of \proposals{} proposals failed well-formedness, and the TCB re-certifies all \mosaicproved{} proofs from scratch in \finalcheckm{}\,min.}

\subsection{Case Study: Full Proof}\label{casestudy:full}

We analyze why compositional reasoning succeeds where monolithic model checking stalls by examining \texttt{core\_iresp\_int\_rtype}, a designer assertion on the writeback ports of MegaBOOM's four integer execution units stating that every micro-op (uop) written back has an integer destination register or no destination.
Proving this property requires reasoning across the full pipeline: the destination type is set in decode and propagated through rename, dispatch, the integer issue queue, register read, and the four integer execution units.

\paragraph{Monolithic proof gets stuck.}
To analyze why monolithic IC3 stalls, we dumped its learned frame clauses and attributed every literal to its module.
On the full design, the assertion's cone of influence spans \irespcoi{} latches.
Monolithic rIC3 reaches frame \irespframe{} in seconds, then stalls on frame \irespstallframe{} for the remainder of the \monobudgeth{}\,h run.
Three-quarters of the literals in frame \irespframe{} reference the integer issue queue, and most omit the uop's destination type entirely.
rIC3 never learns the per-slot invariant that a uop in the integer queue cannot have a destination register of the wrong type. It enumerates clauses bounding how many issue-queue slots can be valid for each combination of ROB head and tail pointers, causing a clause-count explosion that prevents progress.

\paragraph{\mosaic{}'s proof.}
\mosaic{} proves \texttt{core\_iresp\_int\_rtype} in a single agent call (\irespcloseh{}\,h wall time) with an \irespnodes{}-node linear chain that tracks the destination-type invariant stage by stage down the pipeline, one small subsystem per node:
\begin{center}\footnotesize
\texttt{dec} $\to$ \texttt{ren2} $\to$ \texttt{dis} $\to$ \texttt{iss} $\to$ \texttt{rrd} $\to$ \texttt{ireq} $\to$ \texttt{alu} $\to$ \texttt{core\_iresp\_int\_rtype}
\end{center}
\begingroup\emergencystretch=1em
The chain starts without assumptions at \texttt{DecodeUnit} (\decodes{}\,s), then steps through \texttt{RenameStage} (\renames{}\,s), \texttt{BasicDispatcher} (\dispatchs{}\,s), \texttt{IssueUnit\allowbreak Collapsing\_\allowbreak 2} (\intisss{}\,s), \texttt{RegisterRead\_\allowbreak 1} paired with the issue queue (\rrds{}\,s) and alone (\ireqs{}\,s), the four integer ALUs (\alus{}\,s), and finally the target assertion (<0.1\,s).
All \irespnodes{} nodes are proved by IC3 in \iresptotalsolves{}\,s of combined solver time.
In particular, on the issue-queue node, blackboxing the ROB prevents IC3 from chasing ROB-pointer occupancy bounds (which stalled the monolithic IC3 run): it learns the per-slot destination-type invariant in \intisss{}\,s.
\par\endgroup

\resultbox{RQ3}{Compositional model-checking turns a whole-core proof where monolithic IC3 stalls for \monobudgeth{}\,h into an \irespnodes{}-node chain which prove in less than 1\,h.}

\subsection{Case Study: Conditional Proofs}\label{casestudy:cond}

When \mosaic{}'s search budget expires, it returns its partial \proofgraph{} as a \emph{conditional proof}.  The advantage of this conditional proof is that it reveals both how far the proof progressed and where the remaining difficulty concentrates.
In contrast, a monolithic timeout leaves the engineer with no diagnostic information.

Across the \mosaicunresolved{} unfinished proof targets, \mosaiccondproved{} have their target node itself proved under some supporting lemmas, and thus have a \emph{conditional proof}. The remaining 3 targets' child lemmas were insufficient to establish the targets. In total, the subgraph containing all \mosaicunresolved{} targets has  \condopenleaves{} open leaf nodes.

We now focus on a cluster in this graph. In the \condopenleaves{} open leaf nodes, there is a set of \condclusterleaves{} open nodes that together are in the graph of \condclusterblocked{} of the \mosaicunresolved{} unresolved targets.
All \condclusterleaves{} express variants of one core microarchitectural invariant: that the branch-resolution and misprediction updates (\texttt{b1}/\texttt{b2}) delivered by the ALUs to the ROB and LSU are well-formed and are caused by  a live, dispatched branch.

Inspecting these open leaves pinpoints why the search stalled there. Subsystem size is not the cause.
The subsystems involved (e.g., \texttt{RegisterRead} + ALUs, \texttt{Rob}, or \texttt{LSU}) are modest, and other lemmas prove on the exact same subsystems in seconds.
Instead, the bottleneck is monitor complexity: the monitors' state machines introduce 400--2{,}500 ghost state bits, whereas the state machines of the lemmas that were successfully proved used fewer than 100 state bits.
This increase in state size is because agents encoded branch liveness as monolithic ghost trackers quantified over all 20 branch tags and every queue/ROB entry.
This diagnostic tells a verification engineer that certain invariants of branch recovery are essential for proving the correctness of many design invariants.
An engineer could use this insight to reformulate or simplify these branch invariants, potentially resolving this bottleneck. We leave this exploration for future work.

\subsection{Case Study: Assertion Refutation}\label{casestudy:bug}

We now analyze the designer assertion that \mosaic{} refuted, \texttt{dcache\_\allowbreak sc\_\allowbreak fail\_\allowbreak count\_\allowbreak bounded}, a livelock check in the data cache.
\mosaic{} found a short counterexample on the data cache alone, and an agent turned it into a concrete RISC-V program that violates the assertion on the full design at cycle \bugsimcycle{}.
\mosaic{} reported the validated refutation \bugtotalmin{}\,min after starting the check.

\paragraph{The assertion.}
The data cache counts consecutive failed store-conditional (\texttt{SC}) requests to the same address, and the assertion requires this counter to stay below \bugcountlimit{}.
An \texttt{SC} fails without a valid reservation from an earlier load-reserved (\texttt{LR}), and only a successful \texttt{SC} to the same address resets the counter.
On the full core, every \texttt{SC} waits for an empty ROB and flushes the pipeline on commit, so a failing \texttt{SC} reaches the data cache only roughly every \bugscperiod{} cycles.

\paragraph{Monolithic model checking needs a deep search.}
Refuting the assertion requires \bugcountlimit{} failing \texttt{SC}s.
On the full core, reaching that count takes over two thousand cycles, putting a concrete counterexample out of reach of monolithic BMC and causing monolithic IC3 and CIll to time out.

\paragraph{\mosaic{}'s counterexample.}
When \mosaic{} checked the assertion on the data cache with the rest of the core blackboxed, the LSU inputs became free and could issue a failing \texttt{SC} every cycle.
The shortest counterexample shrank to \bugtilecexdepth{} cycles (\bugmetareset{} cycles of metadata reset, \bugpipe{} pipeline cycles, and \bugcountlimit{} consecutive \texttt{SC}s), on a subsystem with \bugtilefactor$\times$ fewer latches than the full core (\bugtilelatches{} vs.~\bugdesignlatches{}).
BMC found this abstract counterexample in \bugbmcs{}\,s.

Because the abstract trace issues one \texttt{SC} per cycle, it is not directly realizable on the full core.
The agent recognized that a simple loop of \texttt{SC} instructions without a preceding \texttt{LR} reproduces the same failure pattern and synthesized a RISC-V program that triggers the assertion on full-design Verilator simulation at cycle \bugsimcycle{} (within a \bugsimcycles{}-cycle simulation).
The agent call took \bugagentmin{}\,min and cost \$\bugagentusd{}.

We note that this violation does not indicate a hardware bug in BOOM: the assertion is a debug check for stuck \texttt{LR}/\texttt{SC} retry loops and implicitly assumes software precedes each \texttt{SC} with an \texttt{LR}, whereas the RISC-V specification permits standalone \texttt{SC} instructions (requiring them to fail, which BOOM does correctly).
Nonetheless, \mosaic{} automatically uncovered a \bugsimcycle{}-cycle legal program that violates the designer's assertion, a deep trace that monolithic tools missed.

\resultbox{RQ3}{When a proof does not finish, \mosaic{}'s conditional proofs localize the shared bottleneck across unresolved targets; when an assertion is false, subsystem blackboxing plus LLM synthesis uncovers deep (\bugsimcycle{}-cycle) full-design counterexamples in minutes.}

\section{Related Work}\label{sec:related}

\paragraph{Functional verification of RTL designs.}
Prior works have explored functional verification for various processors,
spanning through functional verification for the Intel Core i7 execution engine~\cite{kaivola2009i7}, ARM pipelines~\cite{reid2016isaformal}, and other in-order cores~\cite{wolf2017riscvformal,choi2017kami,ploix2025comprehensive}.
However, they either use bounded model checking to check the design's correctness within a limited number of cycles,
or rely on huge manual effort to find out inductive invariants to derive unbounded proofs.

\paragraph{LLMs for RTL verification.}
Given the large manual effort required to build unbounded proof for RTL designs,
prior works explored automatic proof generation with LLMs.
Peled et al.~\cite{peled2026lemmaminers} directly use LLMs to generate inductive invariants to achieve unbounded proof with induction.
CIll~\cite{su2026cill}, built upon the rIC3 model checker~\cite{su2025ric3}, uses LLM-generated helper lemmas to facilitate the model checker for invariant synthesis.
However, both approaches perform monolithic proofs over the full design under test,
which is not scalable to complex designs.

\paragraph{Compositional Proof}
The idea of using assume-guarantee reasoning to perform compositional proof was first adopted to verify software by \cite{misra1981networks,abadi1995conjoining}.
Henzinger et al.~applied it to hardware~\cite{henzinger1998assume}.
McMillan~\cite{mcmillan1999circular} applies induction over time to compositional proof, which allows it to handle more complex assume-guarantee relation, e.g., mutually dependent assumptions.
However, compositional proof requires manual effort and verification expertise to find lemmas,
and soundness guarantee remains challenging.
\mosaic{} uses LLMs to propose lemmas, and uses its mechanically checkable \proofgraph{} to guarantee soundness.

\section{Conclusion}\label{sec:conclusion}
We presented \mosaic{}, a framework that uses LLMs to automate compositional proofs on large
hardware designs such as out-of-order cores.
To ensure soundness despite LLM hallucinations,
\mosaic{} confines proofs to a \proofgraph{} that is mechanically checkable by a small TCB.
\mosaic{}'s \proofgraph{} structure retains proof expressiveness through multi-cycle lemmas and
cross-cycle edges that represent induction over time.
Reformulating \proofgraph{} construction
as a graph search problem and building the graph in small
increments enables optimizations that lead to an efficient-in-practice search algorithm, supported by a
CEGAR-inspired agent harness design.
On MegaBOOM, \mosaic{} fully proved and certified \mosaicproved{} of \assertnonlocal{} non-local designer assertions (compared to \monoproved{} for both monolithic rIC3 and CIll), produced conditional proofs for \mosaiccondproved{} more, and refuted \mosaicrefuted{} assertion with a \bugsimcycle{}-cycle concrete counterexample program.

\begin{acks}
Beyond their use in \mosaic{} itself, the authors used large language models only to edit
this paper's text.
\end{acks}

\bibliographystyle{ACM-Reference-Format}
\bibliography{references}

\appendix
\section{Soundness of \mosaic{} Proof Graphs}%
\label{app:soundness}

We formalize the soundness of \mosaic{}'s compositional proof graphs using trace semantics for safety properties. The core argument projects each full-design trace onto a node's subsystem, applies the local model-checking guarantee, and lifts the result back to the full design. Well-founded lexicographic induction over clock cycles and the topological order of same-cycle edges handles both same-cycle and cross-cycle dependencies.

\subsection{Trace Semantics and Assumptions}

\paragraph{Full Design Traces.}
Let $D = (S, S^0, \step{})$ be the synchronous finite-state machine representing the full design under test (DUT). A finite trace of $D$ is a sequence $\sigma = s_0 s_1 \dots s_n$ such that $s_0 \in S^0$ and $s_t \step{} s_{t+1}$ for all $0 \le t < n$. We denote the set of all finite traces of $D$ by $\mathcal{T}(D)$, and write $\sigma_{\le t} = s_0 \dots s_t$ for the prefix of $\sigma$ up to cycle $t$.

\paragraph{Subsystems and Projection.}
Each predefined subsystem $Z \in \mathcal{Z}$ is obtained from $D$ by blackboxing modules outside $Z$, replacing their outputs with unconstrained inputs. Let $\pi_Z$ denote the projection of a state onto the signals of $Z$.
Because blackboxing only relaxes transition constraints, $Z$ overapproximates $D$ in trace semantics:
\begin{equation}
\label{eq:projection}
\forall \sigma \in \mathcal{T}(D).\quad \pi_Z(\sigma) \in \mathcal{T}(Z).
\end{equation}

\paragraph{Monitors and Locality.}
Each node $u \in V$ of a proof graph $G = (V, E)$ pairs a subsystem $Z_u \in \mathcal{Z}$ with a read-only, causal, non-interfering monitor $M_u$ (having a fixed initial state and a deterministic transition relation) that defines a single-bit predicate $\mathrm{holds}_u$. For any trace $\tau$ of length $n+1$ and cycle $t \le n$, we write $\tau \models_t \varphi_u$ if $\mathrm{holds}_u$ evaluates to true at cycle $t$ when $M_u$ runs on $\tau$. Because \texttt{checkNode} enforces that $M_u$ and all child monitors of $u$ read only signals within $Z_u$, their evaluation is invariant under projection onto $Z_u$ (\emph{Locality}):
\begin{equation}
\label{eq:locality}
\begin{aligned}
&\forall \sigma \in \mathcal{T}(D),\; \forall v \in \{u\} \cup \mathrm{children}(u),\; \forall t \le |\sigma|-1:\\
&\quad \sigma \models_t \varphi_v \iff \pi_{Z_u}(\sigma) \models_t \varphi_v.
\end{aligned}
\end{equation}

\paragraph{Local Verification Guarantee.}
For each node $u \in V$, let $E_{\mathrm{same}}(u)$ and $E_{\mathrm{cross}}(u)$ denote the sets of children of $u$ connected by same-cycle and cross-cycle edges, respectively. When \texttt{checkNode} proves $u$ on $Z_u$, the model checker establishes that for every trace $\tau \in \mathcal{T}(Z_u)$ of length $t+1$:
\begin{equation}
\label{eq:local-mc}
\begin{aligned}
&\Bigl(\forall c \in E_{\mathrm{same}}(u),\, \forall k \le t.\; \tau \models_k \varphi_c\Bigr)\\
&\;\wedge\;
\Bigl(\forall c \in E_{\mathrm{cross}}(u),\, \forall k < t.\; \tau \models_k \varphi_c\Bigr)\\
&\;\implies\;
\tau \models_t \varphi_u.
\end{aligned}
\end{equation}
At $t = 0$, the cross-cycle conjunct is vacuously true, matching the delayed-register encoding in which cross-cycle assumptions are disabled on the reset cycle.

\subsection{Soundness Theorem}

\begin{theorem}[Soundness]
Let $G = (V, E)$ be a well-formed proof graph in which every node $u \in V$ is established (\texttt{u.proved = TRUE}). Then for every finite trace $\sigma \in \mathcal{T}(D)$ of length $n+1$, every cycle $t \le n$, and every node $u \in V$, we have $\sigma \models_t \varphi_u$.
\end{theorem}

\begin{proof}
Because $G$ is well-formed, the subgraph induced by same-cycle edges is acyclic and therefore admits a topological order $\prec$ on $V$ such that $(c \xrightarrow{\mathrm{same-cycle}} u) \implies c \prec u$.

Fix an arbitrary trace $\sigma \in \mathcal{T}(D)$ of length $n+1$. For all $u$, we prove $\sigma \models_t \varphi_u$ by well-founded lexicographic induction on $(t, u) \in \{0, \dots, n\} \times V$ ordered by $  <_{\mathrm{lex}} := (<, \prec)$.

Fix $(t, u)$ and consider the prefix $\sigma_{\le t} \in \mathcal{T}(D)$:
\begin{enumerate}
    \item \textbf{Inductive Hypotheses.}
    \begin{itemize}
        \item For every $c \in E_{\mathrm{same}}(u)$ and every $k \le t$: either $k < t$, or $k = t$ and $c \prec u$. In either case, $(k, c) <_{\mathrm{lex}} (t, u)$, so by the inductive hypothesis and the causality of $M_c$, $\sigma_{\le t} \models_k \varphi_c$.
        \item For every $c \in E_{\mathrm{cross}}(u)$ and every $k < t$: we have $(k, c) <_{\mathrm{lex}} (t, u)$, so by the inductive hypothesis and the causality of $M_c$, $\sigma_{\le t} \models_k \varphi_c$.
    \end{itemize}
    \item \textbf{Project.} By trace inclusion~\eqref{eq:projection}, $\tau := \pi_{Z_u}(\sigma_{\le t}) \in \mathcal{T}(Z_u)$. By Locality~\eqref{eq:locality}, both the same-cycle and cross-cycle assumptions hold on $\tau$.
    \item \textbf{Check.} Because $u$ is established, the local verification guarantee~\eqref{eq:local-mc} yields $\tau \models_t \varphi_u$.
    \item \textbf{Lift.} Applying Locality~\eqref{eq:locality} in reverse gives $\sigma_{\le t} \models_t \varphi_u$. Since $M_u$ is causal (its state at cycle $t$ depends only on states at cycles $0, \dots, t$), we conclude $\sigma \models_t \varphi_u$.
\end{enumerate}
Thus all target properties in $V$ hold at every cycle of every reachable trace of $D$.
\end{proof}

\subsection{Trusted Computing Base (TCB) Obligations}

The proof above makes explicit the three soundness obligations enforced by \mosaic{}'s TCB:
\begin{itemize}
    \item \textbf{Overapproximating blackboxing:} Yosys blackboxing preserves trace inclusion~\eqref{eq:projection}.
    \item \textbf{Monitor well-formedness:} Static analysis accepts a monitor $M_u$ only if all its ports are inputs and it contains no \texttt{assume} statements, so $M_u$ is read-only and non-interfering, and \texttt{checkNode} restricts it to signals in $Z_u$, guaranteeing Locality~\eqref{eq:locality}. The proof additionally assumes that $M_u$ is deterministic with a fixed initial state.
    \item \textbf{Graph well-formedness and re-certification:} \texttt{proveGraph} verifies acyclicity of same-cycle edges, target coverage, and discharges every local query~\eqref{eq:local-mc} from scratch using rIC3. The local guarantee~\eqref{eq:local-mc} relies on the soundness of rIC3's verdicts, on assumptions constraining every cycle up to and including the checked one (\Cref{sec:bg-mc}), and on the delay-register encoding of cross-cycle edges (\Cref{sec:impl}).
\end{itemize}

\end{document}